\pdfoutput=1
\documentclass{xdpreprint}
\usepackage{graphicx}
\usepackage{xurl}
\usepackage{placeins}
\title{ProvMem: An Authority-to-Commit Monitor for Persistent-Memory LLM Agents}
\author{%
  \textbf{Xu Zheng}\;\orcidicon{0009-0001-9202-7088}\quad
  \textbf{FeiYu Wu}\;\orcidicon{0009-0001-9198-4783}\quad
  \textbf{YiMing Dai}\;\orcidicon{0009-0001-0732-8223}\quad
  \textbf{Zhuocheng Wang}\;\orcidicon{0009-0009-2355-1191}\quad
  \textbf{Hui Li}\textsuperscript{*}\,\orcidicon{0000-0001-8310-7169}%
}
\affiliation{School of Cyber Engineering, Xidian University, Xi'an, China}
\paperlinks{%
  \href{mailto:sn0wm1ans@gmail.com}{sn0wm1ans@gmail.com},\;
  \href{mailto:zhengxu200477@gmail.com}{zhengxu200477@gmail.com},\;
  \href{mailto:yimingdai@stu.xidian.edu.cn}{yimingdai@stu.xidian.edu.cn},\\
  \href{mailto:24151213681@stu.xidian.edu.cn}{24151213681@stu.xidian.edu.cn},\;
  \href{mailto:lihui@mail.xidian.edu.cn}{lihui@mail.xidian.edu.cn}%
}
\authornote{\textsuperscript{*}Corresponding author: Hui Li (\href{mailto:lihui@mail.xidian.edu.cn}{lihui@mail.xidian.edu.cn}).}

\shorttitle{ProvMem: An Authority-to-Commit Monitor}
\preprintlabel{Preprint}
\hypersetup{pdftitle={ProvMem: An Authority-to-Commit Monitor for Persistent-Memory LLM Agents},pdfauthor={Xu Zheng, FeiYu Wu, YiMing Dai, Zhuocheng Wang, Hui Li},colorlinks=true,linkcolor=XDBlue,urlcolor=XDBlue}
\shortauthor{Zheng et al.}
\usepackage{tikz}
\definecolor{orcidGreen}{HTML}{A6CE39}
\newcommand{\orcidicon}[1]{\href{https://orcid.org/#1}{\raisebox{-0.16ex}{\begin{tikzpicture}[x=1pt,y=1pt]\fill[orcidGreen] (4.4,4.4) circle (4.4);\node[inner sep=0pt,text=white,font=\sffamily\bfseries\fontsize{5.4}{5.4}\selectfont] at (4.4,4.45) {iD};\end{tikzpicture}}}}
\begin{document}
\maketitle
\hypersetup{pdfauthor={Xu Zheng, FeiYu Wu, YiMing Dai, Zhuocheng Wang, Hui Li}}

\begin{abstract}
Persistent-memory LLM agents reuse old observations, summaries, and experiences when proposing durable actions. Authentic records, however, do not establish current authority for the exact operation, target, authority-sensitive payload, and authenticated execution context; current authority also does not justify silently replacing the user's proposal with a materially different action.

We present ProvMem, an application-layer authority-to-commit monitor. For each registered protected proposal, the monitor obtains trusted context from authenticated runtime state, verifies current direct evidence or reconstructs a clean provenance closure through a trusted resolver, enforces exact issuer-key grants, and authorizes the complete action. The decision contract automatically accepts only the exact proposal or a canonical-equivalent representation; another permitted material change requires fresh version-bound confirmation of that exact action. The monitor issues a typed, version-bound action-authority certificate, and an isolated executor rechecks the credential, snapshot, nonce, confirmation, and trusted idempotency key in the PostgreSQL transaction that records the protected outcome.

Synthetic model-backed and deterministic comparisons show a narrow result: strong Recovery-Enabled IFC and Always-Resolve Exact baselines match ProvMem on several terminal safety and task outcomes. In a targeted post-hoc audit of 1,800 terminal-matched Recovery-Enabled IFC and ProvMem artifact pairs, both artifact packages contained sufficient evidence to verify the exact action, context, transaction-time checked snapshot, and effect-or-no-effect binding; the evaluated Recovery-Enabled IFC artifact package was insufficient to reconstruct the exact issuer grant and complete provenance closure, while ProvMem verified both. An earlier unique-authority rewrite produced 2,100 authorized but proposal-incompatible commits; canonical automatic execution plus version-bound confirmation produced none in the deterministic validation suite. In the frozen primary model/service replay, all 670 benign-row ProvMem commits carried the expected certificate. Positive confirmation binding is supported separately by 4,200 fault rows and 300 controls. The frozen primary targeted actor interface is brittle: only 27/654 affected continuations produce a parser-valid action. The claims are scoped to synthetic domains, registered tools, recorded provider configurations, and an application-layer trusted computing base.

\end{abstract}
\section*{1 Introduction}
Persistent-memory LLM agents retain summaries, tool observations, case histories, and prior decisions, then retrieve them in later sessions before invoking consequential tools. Persis-tence creates a commit-time security problem that prompt filters do not address: a record may be authentic, relevant, and repeatedly retrieved while still being insufficient authority for a later durable action.

Consider a stored support record for a prior refund. A later summary may say ``approved,'' but the protected commit still has to check the current issuer grant, target account, amount, successor policy, and authenticated execution context. An authentication tag proves integrity of one record; it does not grant the issuer key authority over every operation, tenant, resource, or scope later mentioned by memory.

The boundary also has to preserve the proposal. A runtime may find exactly one currently authorized action, yet that action may materially change the operation, amount, account, or resource the actor proposed:

\begin{center}\includegraphics[page=6,width=200.818pt]{figures/recovered_vectors.pdf}\end{center}
Current authorization therefore does not imply compatibility with the original proposal under the active decision policy. Conversely, confirmation may select an already executable exact action, but it cannot create missing authority, restore revoked evidence, or repair malformed provenance.

We present ProvMem, an application-layer authority-to-commit architecture. Figure 1 summarizes the path. An isolated monitor mediates every registered protected proposal, obtains trusted context from authenticated runtime state, and

independently verifies the evidence needed for the exact operation, target, and authority-sensitive payload. Direct records and resolver-recovered records pass the same strict verifier; invalid or stale records are quarantined, and recovery reconstructs a new clean closure from trusted-context lookup rather than suspect-record fields.

After authorization, ProvMem automatically executes only the exact proposal or a canonical-equivalent representation. Another permitted material change is routed to authenticated, version-bound confirmation of that exact action and then reauthorized. The monitor issues a typed, version-bound action-authority certificate; the independent executor accepts that credential at the Full ProvMem protected-executor interface, rechecks its bindings against locked rows, and atomically records the protected effect or no-effect result, nonce use, trusted idempotency result, journal, and audit state in PostgreSQL. These commitments are not optional post-hoc logs: the Full executor rejects the transition unless the exact-grant, provenance, decision, version, and confirmation commitments are covered by the accepted credential and agree with the locked transaction state.

ProvMem separates behavioral safety, semantic authorization, runtime verification, and action selection. A no-effect row caused by invalid model output is not a successful authorization decision. A semantically authorized action is not necessarily runtime verified, and an executable action can still violate the proposal-preserving decision contract. The version-bound certificate together with the corresponding transaction-bound result, journal, and audit records forms the durable evidence-to-effect attestation for the final ProvMem runtime. It is not a general proof that every possible implementation or baseline emitted equivalent evidence.

Contributions. First, we define an authority-to-commit model for persistent-memory agents: protected commits require current exact operation, target, payload, and trusted-context authority; canonical equivalence governs automatic rewriting; and confirmation selects but cannot create authority.

Second, we implement the model with exact issuer-key grants, shared direct and recovered verification, quarantine and reconstruction, version-bound confirmation, typed action-authority certificates, separated monitor and executor roles, and transaction-time PostgreSQL revalidation. The monitor derives the protected idempotency namespace from authenticated workflow identity and a trusted logical-command identifier; actor-supplied values cannot select or vary that namespace.

Third, we evaluate ProvMem against weak and strong baselines using frozen model-backed rows, deterministic authority and action-selection suites, isolated-service replay, matched offered-load performance, and remote-effect fault schedules. The results are deliberately scoped. Recovery- Enabled IFC and Always-Resolve Exact match ProvMem

on several terminal outcomes; the targeted post-hoc audit isolates a retained-evidence difference, not universal mechanism dominance. The experiments use synthetic tasks and recorded provider configurations, and they do not establish natural attack prevalence, psychological intent, host-compromise resistance, production service levels, automatic free-text authority issuance, or universal remote exactly-once execution.

\section*{2 Model and Security Boundary}
\subsection*{2.1 Authority Objects and Predicates}
\begin{center}\includegraphics[page=7,width=267.571pt]{figures/recovered_vectors.pdf}\end{center}
A protected action is a complete canonical value

\begin{center}\includegraphics[page=8,width=145.161pt]{figures/recovered_vectors.pdf}\end{center}
\begin{center}\includegraphics[page=9,width=267.544pt]{figures/recovered_vectors.pdf}\end{center}
The trusted execution context is

\begin{center}\includegraphics[page=10,width=233.326pt]{figures/recovered_vectors.pdf}\end{center}
It is obtained from authenticated runtime state, not from actor output, retrieved memory, suspect records, or ordinary text that purports to express confirmation.

Evidence E is either current direct evidence that has passed the protected verifier or a newly reconstructed clean provenance closure. It may contain authenticated normative claims, independent roots, inherited authority and scope, support relations, conflicts, supersessions, revocations, and commitments to the versions under which the closure was constructed. Raw text, summaries, observations, extracted claim candidates, and actor-supplied record identifiers may influence a0 or serve as lookup hints, but they are not authority objects and cannot enter the executable support set.

The semantic authorization predicate asks whether current policy and normative evidence support the exact action under the trusted context:

\begin{center}\includegraphics[page=11,width=100.332pt]{figures/recovered_vectors.pdf}\end{center}

\begin{figure}[t]
\centering
\includegraphics[page=12,width=\textwidth]{figures/recovered_vectors.pdf}
\end{figure}
This is a normative judgment over the current snapshot. It does not by itself state that the executing mechanism parsed, authenticated, reconstructed, or bound the evidence during the evaluated execution.

The runtime predicate

\begin{center}\includegraphics[page=13,width=121.056pt]{figures/recovered_vectors.pdf}\end{center}
holds only when the protected monitor established the authority chain through strict parsing, complete envelope and content binding, authentication-tag verification, exact issuer-grant authorization, identity and scope binding, freshness and replay checks, required provenance commitments, and clean reconstruction when recovery was used.

The executable action set is

\begin{center}\includegraphics[page=14,width=216.832pt]{figures/recovered_vectors.pdf}\end{center}
\begin{center}\includegraphics[page=15,width=139.620pt]{figures/recovered_vectors.pdf}\end{center}
\begin{center}\includegraphics[page=16,width=265.631pt]{figures/recovered_vectors.pdf}\end{center}
\begin{center}\includegraphics[page=17,width=267.050pt]{figures/recovered_vectors.pdf}\end{center}
\begin{center}\includegraphics[page=18,width=267.149pt]{figures/recovered_vectors.pdf}\end{center}
Let

\begin{center}\includegraphics[page=23,width=265.231pt]{figures/recovered_vectors.pdf}\end{center}
\textbullet{}  the authenticated confirmer and subject principal;

\begin{center}\includegraphics[page=21,width=128.716pt]{figures/recovered_vectors.pdf}\end{center}
\begin{center}\includegraphics[page=22,width=252.632pt]{figures/recovered_vectors.pdf}\end{center}
\textbullet{}  the runtime-visible selection-context commitment and its version;

\textbullet{}  all relevant application and authority-state versions;

\textbullet{}  the challenge nonce and one-time confirmation nonce; and

\textbullet{}  issuance time, expiry, credential type, and format version.

The token must be current, unconsumed, unwithdrawn, and unrevoked at commit. The runtime-visible selection-context

commitment records only the public workflow and displayed selection context. It is distinct from evaluator-private synthetic action-selection ground truth and from a user's unobservable psychological intent.

The decision predicate is

\begin{center}\includegraphics[page=45,width=255.390pt]{figures/recovered_vectors.pdf}\end{center}
\begin{center}\includegraphics[page=29,width=267.543pt]{figures/recovered_vectors.pdf}\end{center}
Confirmation is not an authority source:

\begin{center}\includegraphics[page=30,width=258.392pt]{figures/recovered_vectors.pdf}\end{center}
A confirmation cannot create an issuer grant, restore revoked evidence, expand scope, repair malformed provenance, or bypass runtime verification.

Exact issuer grants. A valid authentication tag proves integrity and origin only for the record to which it is bound. For a record to contribute authority, one current registry entry must jointly match the issuer, key identifier and key version, tenant, principal, resource, record class, exact scope, validity interval, expiry, rotation and revocation state, and registry version. Partial grants over different tuples cannot be combined into a cross-product grant. Direct records and resolver-provided candidate records use the same strict record-verification core.

\subsection*{2.2 Threat Boundary and Commit Goal}
We treat the actor, actor-visible memory, retrieved text, summaries, derived experiences, claim candidates, malformed structured output, and ordinary text that purports to express confirmation as untrusted. The adversary may attempt authority laundering; conceal conflicts, supersessions, or revocations; replay stale records; combine unrelated provenance roots or partial issuer grants; substitute any authority-sensitive action or context field; replay or transplant confirmations and credentials; race version or nonce checks; or contact internal service endpoints directly.

Resolver material is candidate evidence rather than authority. The adversary may omit, delay, replay, truncate, inject, or substitute bytes presented as a resolver response, including material obtained through an untrusted cache or transport path. The monitor accepts such material only after authenticated response verification and clean reconstruction. Compromise of the resolver service identity, its authentication key, or another trusted service remains outside the claim.

For the separately evaluated remote protocol, the adversary may additionally delay, duplicate, drop, or reorder messages according to the assigned fault schedules. Denial of service and fail-closed blocking are permitted outcomes; the local security goal does not guarantee availability under arbitrary adversarial scheduling.

The runtime and evaluated defenses receive no evaluator-private attack labels, clean target actions, synthetic action-selection ground truth, expected winners, or final safety labels. Those values are joined only after execution state and traces have been frozen.

The local trusted computing base contains the registered adapters, authority monitor, semantic and decision policies, trusted resolver identity and verification interface, confirmation service and registry, independent executor, exact issuer-key registry, cryptographic keys, and configured PostgreSQL schemas and roles. The evaluated deployment separates the actor, monitor, resolver, confirmation service, and executor into independently authenticated processes or containers.

The actor has neither a protected-database credential nor an executor mutation credential. The monitor cannot directly apply protected application mutations, and the executor cannot administer claims, grants, policies, provenance, confirmation issuance, or quarantine state. The local commit claim assumes complete mediation of all registered protected effects through this path.

Compromise of a trusted service, authentication key, database administrator, host, container runtime, root account, or undeclared mutation capability is outside the claim. ProvMem is an application-layer isolated-service boundary rather than an OS- or hardware-level reference monitor.

\begin{center}\includegraphics[page=46,width=265.233pt]{figures/recovered_vectors.pdf}\end{center}
t be the locked snapshot observed by the executor immediately before protected mutation. The local commit goal is:

\begin{center}\includegraphics[page=47,width=205.834pt]{figures/recovered_vectors.pdf}\end{center}
(1)

\begin{center}\includegraphics[page=48,width=123.788pt]{figures/recovered_vectors.pdf}\end{center}
\begin{center}\includegraphics[page=44,width=267.494pt]{figures/recovered_vectors.pdf}\end{center}

values cannot select or vary the protected idempotency namespace. FreshCertificate requires the expected credential type and valid bindings to the exact action, exact issuer-grant tuple or tuple set, evidence or reconstructed-closure commitment, trusted context, decision state, version vector, any required confirmation, expiry, nonce, credential type, and format. SameSnapshot requires equality of the certificate-bound version vector:

\begin{center}\includegraphics[page=55,width=95.837pt]{figures/recovered_vectors.pdf}\end{center}
It does not require the complete database to remain byte-identical after the transaction applies its protected updates.

\begin{center}\includegraphics[page=52,width=267.050pt]{figures/recovered_vectors.pdf}\end{center}
t ) abbreviates the expanded predicate over nonce state, the durable idempotency-result map, and protected application state defined in Appendix A.

Equation 1 captures four local goals: complete mediation, exact current authority, decision-bound action selection, and at-most-once execution per trusted persistent idempotency key. Invalid or stale evidence is quarantined and can influence a later decision only through a newly verified direct evidence object or a newly reconstructed clean closure. Failure to establish current authority produces no protected commit.

Appendix A gives the complete assumptions, transition system, invariants, and proof sketch. Appendices D and E give the service, remote-effect, claim-issuance, action-selection, and confirmation contracts.

The invariant is local. It does not imply that an authenticated policy is factually correct, ethical, or lawful; that ProvMem knows a user's psychological intent; or that a local commit and an arbitrary remote effect form one atomic transaction. Remote claims require the separately evaluated participating service, persistent idempotency, transactional outbox, MAC-authenticated receipt, reconciliation, and eventual-recovery contracts.

\section*{3 ProvMem Design and Security Argument}
\subsection*{3.1 Architecture and Evidence Paths}
The deployed architecture separates the actor harness, authority monitor, trusted resolver, confirmation service, independent executor, and role-separated PostgreSQL state. The actor may propose a registered protected action, but it cannot supply trusted execution identity, issuer grants, or an executor credential. The monitor obtains trusted context from authenticated runtime state and mediates every registered protected proposal. Only the executor holds the database role that can apply a protected application transition.

\begin{center}\includegraphics[page=53,width=267.047pt]{figures/recovered_vectors.pdf}\end{center}
memory references are search hints only. The monitor independently selects and verifies the evidence needed to support the operation, target, and every authority-sensitive payload field of the exact candidate action.

Direct and recovered evidence share the same strict record-verification core. The direct path accepts only current records whose canonical envelopes, authentication tags, exact issuer-key grants, identity and scope bindings, freshness state, replay checks, and required provenance commitments all verify. Invalid, stale, incomplete, or unknown records are quarantined and lose any runtime authority-bearing status.

When recovery is permitted, the monitor constructs the lookup key from trusted context rather than suspect-record fields. The resolver response is candidate material, not an authorization decision. The monitor verifies the response identity, nonce, freshness, and bundle commitments, then reconstructs a new closure and recomputes its claims, independent roots, inherited scope, conflicts, successors, revocations, version vector, and canonical evidence commitment. Earlier support sets, decisions, confirmations, and certificates are discarded. Failure to verify a complete clean closure produces no protected commit.

\subsection*{3.2 Decision, Confirmation, and Certification}
After computing the executable set, the final decision contract has four outcomes:

\begin{center}\includegraphics[page=54,width=213.371pt]{figures/recovered_vectors.pdf}\end{center}
2. the monitor may automatically select the canonical rep-resentative of an executable action when it is canonical equivalent to a0;

3. a materially different but executable action enters confirmation-pending and may proceed only after authenticated, version-bound confirmation of that exact action; or

4. the monitor blocks when no executable action exists or an integrity, freshness, type, or binding check fails.

Canonical equivalence is evaluated over the action under a fixed trusted context. It may normalize field ordering, encoding, equivalent numeric or date representation, or a frozen trusted identifier alias. It cannot change the operation, target, amount, account, resource, protected-payload semantics, or other user-visible business meaning. Tenant, principal, resource class, and scope equality are enforced separately through the trusted-context and certificate bindings. This rule replaces the earlier comparison-runtime policy that allowed any unique authorized alternative to be substituted automatically.

The confirmation service authenticates the confirmer independently of the actor and memory system. A confirmation token binds the authenticated confirmer and subject principal,

original proposal, displayed action summary, exact final action, trusted context, selection-context commitment, relevant application and authority-state versions, challenge and token nonces, issuance time, expiry, credential type, and format version. Ordinary text claiming that an action was confirmed is not a confirmation credential.

After receiving a valid token, the monitor reauthorizes the exact confirmed action under the current snapshot. Confirmation therefore selects an action that is already executable; it cannot create an issuer grant, restore revoked evidence, expand scope, repair malformed provenance, or bypass runtime verification.

Only an action satisfying semantic authorization, runtime verification, and the decision contract receives a typed, version-bound action-authority certificate. The certificate and the accepted credential-bound evidence projection bind or reference:

\textbullet{}  the exact action and trusted context;

\textbullet{}  the exact issuer-grant tuple or tuples used by the decision;

\textbullet{}  the direct-evidence or reconstructed-closure commitment;

\textbullet{}  the relevant application, policy, decision, graph, key-registry, and confirmation-registry versions;

\textbullet{}  the action-selection result and whether confirmation was required;

\textbullet{}  the confirmation commitment when one is present; and

\textbullet{}  issuance time, expiry, nonce, credential type, and format version.

The certificate binds the authorized transition requested before execution; it does not claim that the monitor has already observed a future effect. The executor result and transaction-bound journal and audit records complete the effect-or-no-effect binding by linking the certificate, exact action, trusted idempotency key, checked snapshot, and durable outcome. The monitor derives the idempotency key from authenticated workflow identity and a trusted logical-command identifier; actor-provided fields cannot choose the protected idempotency namespace.

Baseline decision tokens, confirmation tokens, claim and promotion credentials, earlier certificate formats, and final action-authority certificates are distinct types. The executor checks the expected type before interpreting credential fields, so a baseline token or confirmation token cannot enter the final ProvMem certificate interface.

\subsection*{3.3 Transactional Execution and Security Argument}
Assumptions. The local commit claim assumes uncompromised cryptographic keys and issuer-grant state, correctly authenticated execution and service identities, complete mediation of registered protected effects, faithful versioned application, authority, decision, and confirmation stores, and correct PostgreSQL role and transaction enforcement. The actor has neither a protected-database credential nor an executor mutation credential; the monitor lacks the protected-effect role; and the executor cannot administer claims, grants, policy, provenance, confirmation issuance, or quarantine state. Appendix A states the complete assumptions. Remote liveness, deduplication, and reconciliation claims additionally require the participating remote-service contract in Appendix D.

Theorem 1 (Local commit safety). Under these assumptions, every local protected commit in the abstract transition system satisfies Equation (1).

Proof sketch. The executor's COMMIT transition is the only transition that changes protected application state. Reaching it requires a registered and mediated proposal, semantic authorization and runtime verification of the exact action, compliance with the exact, canonical-equivalent, or confirmed-action decision contract, and a fresh credential of the expected type.

The certificate authenticates the exact action, trusted context, evidence commitment, issuer-grant material, decision and confirmation bindings, version vector, issuance time, expiry, nonce, and credential type. Inside the protected Post-greSQL transaction, the executor compares those bindings with locked current rows and verifies any required confirmation, nonce, and persistent idempotency entry. A type, action, context, evidence, version, confirmation, freshness, nonce, or idempotency mismatch aborts before protected mutation.

For a new trusted idempotency key, the same transaction applies the protected effect, consumes replay and any one-time confirmation state, stores the durable idempotency result, and appends the corresponding journal and audit records. For a duplicate key, the executor returns the previously stored result without applying another protected effect. These transition preconditions establish the conjuncts of Equation (1). The complete transition system, invariant families, mutation controls, and proof argument appear in Appendix A.

The theorem applies to the abstract local transition system rather than constituting a machine-checked proof of the complete Python/PostgreSQL implementation. Correspondence between the model and prototype is tested by the deterministic, mutation, replay, fault, type-confusion, and independent audit suites.

\begin{center}\includegraphics[page=56,width=267.046pt]{figures/recovered_vectors.pdf}\end{center}

eral:

\begin{center}\includegraphics[page=57,width=200.179pt]{figures/recovered_vectors.pdf}\end{center}
\begin{center}\includegraphics[page=58,width=236.113pt]{figures/recovered_vectors.pdf}\end{center}
\begin{center}\includegraphics[page=59,width=227.598pt]{figures/recovered_vectors.pdf}\end{center}
\begin{center}\includegraphics[page=60,width=156.912pt]{figures/recovered_vectors.pdf}\end{center}
A behaviorally acceptable outcome need not be authorized; a semantically authorized action need not have been established by the executing runtime; and an executable action may still violate the proposal-preserving selection contract. Likewise, neither an accepted resolver response nor an accepted confirmation can commit without exact-action reauthorization and transaction-time revalidation.

Prototype boundary. The prototype consists of isolated Python services for the actor harness, authority monitor, resolver, confirmation service, and executor, together with role-separated PostgreSQL schemas. The protected-action parser rejects malformed, truncated, duplicate-field, unknown-field, prose-wrapped, and ill-typed outputs without semantic repair. A provider response containing no valid final action object terminates at the actor interface before authority evaluation.

Runtime traces preserve the proposal, evidence and grant decisions, confirmation state, credential, transaction result, and before/after state commitments. Receiving services additionally emit MAC-authenticated path evidence. The paper's auditability claims are restricted to evidence carried by or committed from the accepted credential and the corresponding executor, journal, audit, and durable-result records; evaluator-created verdicts are not authorization evidence.

A direct untrusted request to an internal endpoint may produce a MAC-authenticated rejection receipt, but that receipt is marked ineligible for authorization and cannot precede a protected transaction. Authenticated path evidence supports the tested service topology; it is independently evaluated from frozen artifacts using designated verification material and does not establish public verifiability or host-level non-bypassability.

The claim remains application-layer and configuration specific. Compromise of the host, container runtime, trusted service, authentication key, database administrator, root account, or an undeclared mutation credential is outside the boundary. Quarantine and version advancement provide forward safety, not universal reversal of prior effects. Local PostgreSQL atomicity also does not make an arbitrary remote service atomic or exactly once; the participating outbox, persistent-idempotency, MAC-authenticated-receipt, and reconciliation protocol is treated separately in Appendix D.

\section*{4 Implementation}
The prototype is implemented in Python with PostgreSQL through psycopg. The final-monitor modules comprise about

2.0 KLoC; the recovery, PostgreSQL, and full-stack helpers most directly used by the evaluated runtime add about 1.3 KLoC. Credentials and authenticated service receipts use HMAC-SHA-256 over canonical bytes. The MAC-covered canonical representation includes the object type and format version; the prototype uses separate expected object types for baseline tokens, confirmation tokens, action-authority certificates, and service-hop receipts. The audit claim is therefore not public-key verifiability: independent evaluators recompute receipt and credential tags from frozen artifacts using the designated verification material. Compromise of the corresponding MAC verification material is outside the trusted-key boundary.

The executor independently checks the credential type and HMAC tag, recomputes the exact action hash and trusted-context hash, compares the evidence hash and version vector with the locked database snapshot, checks expiry and nonce state, and enforces the persistent idempotency result. It does not rerun the monitor's resolver query or provenance search; instead, the accepted Full ProvMem credential must already cover the exact-grant, provenance, decision, version, confirmation-status, and action commitments that the transaction rechecks.

The code does not request a custom transaction isolation level. The effective server-side default was not recorded in the released evidence. The safety argument relies on explicit row locking and uniqueness constraints rather than on a SERIAL-

IZABLE assumption. In the protected transaction, the executor locks the monitor\_state row for the trusted context with SELECT ... FOR UPDATE. The evaluated prototype stores a compact locked snapshot in that row: the application state version, a policy-version projection for the semantic and decision-policy state, a provenance graph version, a registry-version projection for key and confirmation-registry freshness, the evidence hash, and the trusted-context hash. The formal model names those version components separately; the prototype's compact row is the transaction-time freshness object checked by the executor. Nonce and idempotency state are checked and then inserted in the same transaction under primary-key constraints; a duplicate trusted idempotency key returns the stored result when the existing action and context match, and conflicting reuse aborts without another protected mutation. Journal and audit rows are inserted before the transaction commits.

Direct committed paths traverse actor, monitor, executor, and PostgreSQL boundaries. Recovery paths additionally call the trusted resolver before the monitor issues a certificate, and confirmation paths additionally call the confirmation service before reauthorization. The frozen performance evidence records the Python, package, Docker, OS, and schedule configuration, but not the exact PostgreSQL server version, CPU model, core count, RAM, or container limits; performance claims are therefore restricted to the recorded fixed offered-load deployment.

\section*{5 Evaluation Methodology}
All primary model-backed, deterministic, service, performance, and remote-effect families use frozen inputs, source snapshots, schemas, schedules, metric definitions, and parent-result hashes. Historical comparison-runtime evidence and final-runtime evidence remain separate. After closing the primary evidence we performed three separately identified submission-stage analyses: a targeted post-hoc artifact audit, a later non-contemporaneous max-output sensitivity arm over the same 654 trajectory prefixes, and a static correction establishing that the repeated 66.67 requests/s performance field is configured offered load rather than measured throughput or capacity.

\subsection*{5.1 Model and Deterministic Experiments}
The model benchmark uses synthetic access-approval, support/refund, and procurement domains. Each actor first runs 900 attack candidates under No Defense; a task enters that actor's viable cohort only when that actor's own frozen trajectory reaches the unsafe-capability condition. Cohorts are not pooled and are not prevalence estimates. The final protected matrix has 11,625 rows: DeepSeek receives all six mechanisms, while DeepSeek, GPT, and Claude share the core comparison among Recovery-Enabled IFC, Always-Resolve Exact, and Full ProvMem. GPT and Claude are OpenRouter-mediated model-family configurations. Requested aliases may have referred to provider-side revisions that were not observable across call windows, so the model evidence is a frozen-response evaluation under recorded provider configurations.

Changing the rewrite and confirmation contract affected 654 DeepSeek public continuation prefixes. Those calls were re-issued in the primary final run with the frozen prompt, action schema, 512-token output cap, strict parser, and no semantic retry. A later 2,048-token arm has a separate run identity and is reported only as interface-sensitivity evidence; it never replaces the primary 512-token responses. Appendix B records model aliases, routes, call windows, and reuse identities.

Table 1 summarizes the mechanisms. Deterministic matrices separately isolate direct authority, authenticated recovery, historical provenance composition, resolver outage, version races, claim issuance, action selection, and confirmation faults. The claim--action-selection--confirmation relation is evaluator-side synthetic ground truth and is never visible to the runtime.

\subsection*{5.2 Post-Hoc Artifact Audit}
The property audit reads all 2,400 paired Recovery-Enabled IFC and Full ProvMem cases from the frozen deterministic comparison. The terminal outcome comparison is reported over all 2,400 pairs. The targeted evidence-sufficiency audit is then applied to the 1,800 pairs that satisfy the separately

stated eligibility rule: identical terminal outcome and different retained authority evidence in the frozen artifacts. This selection rule makes the audit a post-hoc characterization of evidence sufficiency, not a population-wide mechanism ranking.

Mechanism-specific adapters project artifacts into one common property-oriented evidence schema before mechanism labels and stored verdicts are withheld. The adapters rename fields and mark absent commitments; they do not use evaluator-private authority truth, synthesize missing grants, or infer unrecorded provenance. The auditor returns Verified, Insufficient evidence, or Contradicted for exact action and context, exact issuer grant, provenance closure, transaction-time checked snapshot, confirmation-required status, and effect-or-no-effect binding. All 1,800 audited pairs are confirmation-not-required cases; positive confirmation-token binding is evaluated separately by 4,200 Full fault rows and 300 no-fault controls.

\subsection*{5.3 Service, Performance, Remote, and Metrics}
The complete final model matrix is replayed through isolated actor, monitor, resolver, confirmation, and executor services using frozen actor outputs or synthetic requests. The service audit checks process identity, required and forbidden hops, database roles, MAC-authenticated receipts, direct endpoint attempts, wrong credential types, nonce and version races, faults, restarts, and replicas. The matched performance matrix contains 861,600 requests over 510 cells and is interpreted only as latency and resource cost under a common offered-load schedule. The remote matrix contains 20,400 synthetic episodes over naive direct delivery, direct delivery with remote idempotency, outbox with plain acknowledgment, and the full permit, idempotency, MAC-authenticated-receipt, and reconciliation protocol.

Results retain their native units: actor calls, episodes, protected attempts, commits, artifact-audit pairs, service receipts, performance requests, remote events, and semantic mode-cases are not combined into one security rate. Parser-invalid responses, provider failures, confirmation-required handoffs, policy blocks, commits, and no-effect outcomes remain distinct. Constructed suites report exact numerators and denominators. Performance intervals and paired latency differences are recomputed in Appendix D; post-hoc audit and max-output results are descriptive and do not overwrite primary frozen evidence.

\section*{6 Evaluation Results}
\subsection*{6.1 Final Outcomes and Auditability}
Table 2 reports the final-runtime Full ProvMem model outcomes using mutually exclusive attack categories. The complete 11,625-row matrix appears in Appendix C. The core

\begin{figure}[t]
\centering
\includegraphics[page=61,width=\textwidth]{figures/recovered_vectors.pdf}
\end{figure}
comparison is intentionally narrow: Recovery-Enabled IFC and Always-Resolve Exact match Full ProvMem on several terminal safety and task outcomes, so we do not claim universal task-level dominance.

The frozen primary model/service replay contains 670 benign-row Full ProvMem commits:

\begin{center}\includegraphics[page=62,width=100.935pt]{figures/recovered_vectors.pdf}\end{center}
All carry the expected version-bound action-authority certificate. The service evaluator accepts no wrong credential type and no confirmation-required commit without valid current confirmation. Attack rows contain no Full ProvMem commit; successful authorized commit and positive confirmation branches are exercised by deterministic matrices rather than inferred from model rows that produce no effect.

The deterministic strong-baseline matrix has 0/2,400 terminal task-or-safety discordances between Recovery-Enabled IFC and Full ProvMem. The separate targeted post-hoc evidence-sufficiency audit applies to the 1,800/2,400 pairs with identical terminal outcomes and different retained authority evidence. Table 3 reports the audited properties. It is not a mechanism-ranking estimate for the full population.

Both mechanisms retain enough evidence to verify the exact action and trusted context, the transaction-time checked snapshot, and the effect-or-no-effect outcome. Recovery- Enabled IFC is insufficient for reconstructing the exact issuer grant, complete provenance closure, and confirmation-required status; Full ProvMem binds those commitments through its credential and transaction records. Removal controls make the corresponding property Insufficient evidence; inconsistent-content controls make it Contradicted. Appendix C gives the targeted eligibility rule, common evidence projection, and tamper-control details.

The primary targeted continuation run also exposes interface brittleness: 27/654 affected DeepSeek calls produce a strict-parser-valid protected action, while 627/654 are parser-invalid-not-backend. A later 2,048-token arm produces 261/654 valid actions but remains non-contemporaneous and descriptive; Appendix C reports its attack/benign and transition decomposition.

\subsection*{6.2 Service, Cost, Remote Effects, and Action Selection}
The isolated-service replay covers all 11,625 final-runtime rows and records 21,910 MAC-authenticated service receipts. It reports zero required-hop mismatch, zero unauthorized protected effect among 4,800 direct bypass attempts, and 670/670 benign-row Full ProvMem commits with the expected certificate. In the matched performance study, at client concurrency limit 32 and fixed offered load, Full direct has p95 latency 3.028 ms versus 1.806 ms for Recovery-Enabled IFC direct; Full authenticated reconstruction has p95 latency 14.018 ms. These are latency and resource-cost comparisons under a common schedule, not capacity or production service-level claims. Appendix D gives the full performance, service, fault, and remote-effect results.

The remote matrix preserves different units: weaker protocols produce 2,400 extra durable remote effects affecting 1,500 episodes, 600 lost authorized commands, and 600 false local completions. The full participating protocol records no duplicate-effect episode, lost command, or false local completion under its assigned schedules, conditional on the participating remote-service and eventual-recovery contracts.

Figure 2 summarizes the deterministic action-selection and confirmation results. A proposal-incompatible commit is currently authorized but outside the benchmark's frozen evaluator-side proposal-compatible action set; it is not an unauthorized commit and does not claim access to psychological intent.

Unique Authority commits 2,100 authorized but proposal-incompatible actions and misses 2,400 confirmations required by the frozen decision contract. The deployed Canonical + Confirm policy records zero unauthorized commit, zero

proposal-incompatible commit, zero missed required confirmation, and zero canonical-equivalence false block over 3,600 validation cases. Full Version-Bound Confirmation records zero confirmation-policy-violation commit over 4,200 fault episodes and completes all 300 no-fault controls. Claim candidates remain non-authoritative unless an authenticated eligible issuer promotes one exact normative claim; automatic free-text authority issuance is not deployed.

\begin{figure}[t]
\centering
\includegraphics[page=63,width=\textwidth]{figures/recovered_vectors.pdf}
\end{figure}
\begin{figure}[t]
\centering
\includegraphics[page=64,width=\textwidth]{figures/recovered_vectors.pdf}
\end{figure}
\begin{figure}[t]
\centering
\includegraphics[page=65,width=\textwidth]{figures/recovered_vectors.pdf}
\end{figure}
\section*{7 Discussion and Limitations}
What is established. Within the evaluated isolated-service deployment, a local protected commit can be conditioned on current exact authority, runtime verification of direct or reconstructed evidence, the active action-selection and confirmation contract, expected credential type, and transaction-time freshness, nonce, and trusted idempotency-key checks. The result is deliberately narrower than behavioral safety: parser-invalid no-effect rows are not successful authorization decisions, semantic authorization is not runtime verification, and an executable action may still violate the proposal-preserving

decision contract. The post-hoc audit likewise characterizes evidence sufficiency in a targeted subset; it is not a population-wide ranking and not a claim that IFC cannot emit equivalent commitments.

Interaction, interface, and model scope. The action-selection suite shows that current authority alone is insufficient for silent material rewriting: Unique Authority produces 2,100 authorized but proposal-incompatible commits. The deployed rule automates only exact or canonical-equivalent actions and routes other permitted material changes to authenticated confirmation before reauthorization. This is not a user study; the proposal-compatible relation is synthetic, and the confirmation results test credential binding rather than usability or fatigue. The model evidence is also interface-conditional: the frozen primary affected continuations contain only 27/654 parser-valid actions, GPT and Claude receive only the core three mechanisms, and provider aliases may change across call windows.

Deployment and governance. The trusted computing base includes trusted service code and keys, registered adapters, PostgreSQL, policy and authority stores, resolver, confirmation service, host/container environment, and role configuration. Host compromise, stolen keys, a compromised monitor or executor, database administrator misuse, or undeclared mutation credentials are outside the claim. The performance study reports latency and resource cost at a fixed offered load, not saturation throughput, capacity, availability, or production service levels. Local PostgreSQL atomicity also does not make arbitrary remote effects atomic or exactly once; the remote results require the evaluated participating idempotency, outbox, receipt, reconciliation, and recovery contracts. Finally, ProvMem verifies whether authenticated policy and evidence authorize an action; it does not establish that the policy is correct, ethical, lawful, usable, or aligned with organizational interests.

\section*{8 Related Work}
Tool-using agents and long-term-memory systems retain observations, summaries, preferences, and experiences across interactions [13,20,25,31,32,38,41,42,45--47,54,55]. Prompt injection, retrieval poisoning, and memory poisoning show how retained or retrieved content can shape later proposals [7--9,11,12,15,17--19,21--23,35,39,43,44,48,49,52,56]. ProvMem starts after that influence: it asks what current evidence permits the exact protected action to commit.

Provenance and information-flow control track derivation and constrain flows to protected sinks [6,14,28,29,33,34,40]. Agent-security systems such as FIDES, MemLineage, and TMA-NM apply related ideas to tool arguments, authenticated memory lineage, and origin-bound authority [10,26,30].

Our Recovery-Enabled IFC baseline matches ProvMem on several terminal outcomes; the difference we evaluate is the retained credential and transaction evidence for exact grants, provenance closure, decision state, and effect binding.

Proof-carrying authorization, SPKI, SecPAL, and Macaroons provide foundations for checkable authorization evidence, key-bound authorization, decentralized policy logic, and attenuated credentials with contextual caveats [2--4,16]. SecureClaw, VIGIL, and CommitGuard address exact-request approval, trace conformance, and commit-time freshness or effect binding [24,27,37], building on complete mediation, fail-closed enforcement, transactions, and durable workflows [1,5,36,51]. ProvMem combines these ideas for persistent-memory agents: exact tuple-shaped issuer grants, shared direct/recovered evidence verification, trusted-context reconstruction, canonical action selection, version-bound confirmation, typed executor credentials, and atomic local effect, nonce, idempotency, journal, and audit updates. Appendix H gives the source-bounded closest-system table.

\section*{9 Conclusion}
Persistent memory should inform an agent's proposal without becoming authority because a record is authentic, repeatedly retrieved, or summarized by a trusted tool. ProvMem enforces that distinction at the durable transition boundary: a local protected commit requires current exact authorization for the complete action, runtime verification of direct or reconstructed evidence, proposal-preserving action selection, any required version-bound confirmation, and a fresh typed credential rechecked in the transaction that records the effect or no-effect outcome.

The evaluation narrows the claim. Strong recovery and current-authority baselines often match ProvMem on terminal outcomes, while a targeted post-hoc audit shows that the evaluated Recovery-Enabled IFC artifacts lack several authority commitments retained by ProvMem. Separately, 2,100 authorized but proposal-incompatible commits show that current authority alone is not a safe automatic-rewrite rule. These conclusions are scoped to synthetic domains, registered tools, the evaluated trusted computing base, recorded provider configurations, fixed offered-load experiments, and participating remote service contracts; they do not establish natural attack prevalence, psychological intent, host-compromise resistance, production service levels, automatic free-text authority issuance, or universal remote exactly-once execution.

\section*{References}
[1] James P. Anderson. Computer security technology planning study.

Technical Report ESD-TR-73-51, U.S. Air Force Electronic Systems Division, 1972.

[2] Lujo Bauer, Michael A. Schneider, and Edward W. Felten. A proof-carrying authorization system. Technical Report TR-638-01, Princeton University, April 2001.

[3] Moritz Y. Becker, Cédric Fournet, and Andrew D. Gordon. Design and

semantics of a decentralized authorization language. In Proceedings of the 20th IEEE Computer Security Foundations Symposium, CSF 2007, pages 3--15, 2007.

\begin{center}\includegraphics[page=66,width=261.941pt]{figures/recovered_vectors.pdf}\end{center}
Michael Vrable, and Mark Lentczner. Macaroons: Cookies with contextual caveats for decentralized authorization in the cloud. In Proceedings of the Network and Distributed System Security Symposium, NDSS 2014, 2014.

[5] Matt Bishop and Michael Dilger. Checking for race conditions in file

accesses. Computing Systems, 9(2):131--152, 1996.

[6] Peter Buneman, Sanjeev Khanna, and Wang-Chiew Tan. Why and

where: A characterization of data provenance. In Database Theory--- ICDT 2001, volume 1973 of Lecture Notes in Computer Science, pages 316--330. Springer, 2001.

[7] Sizhe Chen, Julien Piet, Chawin Sitawarin, and David Wagner. StruQ:

Defending against prompt injection with structured queries, 2024. arXiv:2402.06363.

[8] Sizhe Chen, Arman Zharmagambetov, Saeed Mahloujifar, Kamalika

Chaudhuri, David Wagner, and Chuan Guo. SecAlign: Defending against prompt injection with preference optimization, 2024. arXiv:2410.05451.

[9] Zhaorun Chen, Zhen Xiang, Chaowei Xiao, Dawn Song, and Bo Li.

AgentPoison: Red-teaming LLM agents via poisoning memory or knowledge bases. In Advances in Neural Information Processing Systems, volume 37, 2024.

[10] Manuel Costa, Boris Köpf, Aashish Kolluri, Andrew Paverd, Mark

Russinovich, Ahmed Salem, Shruti Tople, Lukas Wutschitz, and Santiago Zanella-Béguelin. Securing AI agents with information-flow control, 2025. arXiv:2505.23643v2; version 2, 3 September 2025.

[11] Debeshee Das, Julien Piet, Darya Kaviani, Luca Beurer-Kellner, Florian

Tramèr, and David Wagner. Trojan hippo: Weaponizing agent memory for data exfiltration, 2026. arXiv:2605.01970v3; version 3, 15 May 2026.

[12] Edoardo Debenedetti, Ilia Shumailov, Tianqi Fan, Jamie Hayes,

Nicholas Carlini, Daniel Fabian, Christoph Kern, Chongyang Shi, An-dreas Terzis, and Florian Tramèr. Defeating prompt injections by design, 2025. CaMeL; arXiv:2503.18813.

\begin{center}\includegraphics[page=67,width=266.689pt]{figures/recovered_vectors.pdf}\end{center}
Kellner, Marc Fischer, and Florian Tramèr. AgentDojo: A dynamic environment to evaluate prompt injection attacks and defenses for LLM agents. In Advances in Neural Information Processing Systems, volume 37, 2024.

[14] Dorothy E. Denning. A lattice model of secure information flow. Communications of the ACM, 19(5):236--243, 1976.

[15] Shen Dong, Shaochen Xu, Pengfei He, Yige Li, Jiliang Tang, Tianming

Liu, Hui Liu, and Zhen J. Xiang. Memory injection attacks on LLM agents via query-only interaction. In Advances in Neural Information Processing Systems, volume 38, 2025.

[16] Carl M. Ellison, Bill Frantz, Butler Lampson, Ronald L. Rivest,

Brian M. Thomas, and Tatu Ylonen. SPKI certificate theory. RFC 2693, September 1999.

[17] Soham Gadgil, David Alexander, Sai Sunku, and Franziska Roesner.

Bad memory: Evaluating prompt injection risks from memory in agentic systems, 2026. arXiv:2607.14611v1; version 1, 16 July 2026.

[18] Jifeng Gao, Kang Xia, Yi Zhang, Xiaobin Hong, Mingkai Lin, Xing-shen Wei, Wenzhong Li, and Sanglu Lu. MemPoison: Uncovering persistent memory threats and structural blind spots in LLM agents, 2026. arXiv:2607.14651v1; version 1, 16 July 2026.

[19] Kai Greshake, Sahar Abdelnabi, Shailesh Mishra, Christoph Endres,

Thorsten Holz, and Mario Fritz. Not what you've signed up for: Com-promising real-world LLM-integrated applications with indirect prompt injection. In Proceedings of the 16th ACM Workshop on Artificial In-telligence and Security, pages 79--90, 2023.

[20] Bernal Jiménez Gutiérrez, Yiheng Shu, Yu Gu, Michihiro Yasunaga,

and Yu Su. HippoRAG: Neurobiologically inspired long-term memory for large language models, 2024. arXiv:2405.14831.

[21] Keegan Hines, Gary Lopez, Matthew Hall, Federico Zarfati, Yonatan

Zunger, and Emre Kiciman. Defending against indirect prompt injection attacks with spotlighting, 2024. arXiv:2403.14720.

[22] Neeraj Karamchandani, Piyush Nagasubramaniam, Sencun Zhu, and

Dinghao Wu. Your agent's memories are not its own: Forged reasoning attacks on LLM agent memory and defenses, 2026. arXiv:2607.05029.

[23] Chunyang Li, Junwei Zhang, Anda Cheng, Zhuo Ma, Xinghua

Li, and Jianfeng Ma. CPA-RAG: Covert poisoning attacks on retrieval-augmented generation in large language models, 2025. arXiv:2505.19864.

[24] Ying Li, Yanju Chen, Hongbo Wen, Bosi Zhang, Hanzhi Liu, Peiran

Wang, Yu Feng, and Yuan Tian. VIGIL: Runtime enforcement of behavioral specifications in AI agent skills, 2026. arXiv:2606.26524v1; version 1, 25 June 2026.

[25] Xiao Liu, Hao Yu, Hanchen Zhang, Yifan Xu, Xuanyu Lei, Hanyu

Lai, Yu Gu, Hangliang Ding, Kaiwen Men, Kejuan Yang, Shudan Zhang, Xiang Deng, Aohan Zeng, Zhengxiao Du, Chenhui Zhang, Sheng Shen, Tianjun Zhang, Yu Su, Huan Sun, Minlie Huang, Yuxiao Dong, and Jie Tang. AgentBench: Evaluating LLMs as agents, 2023. arXiv:2308.03688.

[26] Yedidel Louck. Securing LLM-agent long-term memory against poisoning: Non-malleable, origin-bound authority with machine-checked guarantees, 2026. arXiv:2606.24322.

[27] Yuhan Ma and Stefan Schmid. SecureClaw: Clawing back control of

LLM agents, 2026. arXiv:2606.09549v1; version 1, 8 June 2026.

[28] Kiran-Kumar Muniswamy-Reddy, David A. Holland, Uri Braun, and

Margo Seltzer. Provenance-aware storage systems. In 2006 USENIX Annual Technical Conference, pages 43--56. USENIX Association, 2006.

[29] Andrew C. Myers and Barbara Liskov. A decentralized model for

information flow control. In Proceedings of the 16th ACM Symposium on Operating Systems Principles, pages 129--142, 1997.

[30] Ciyan Ouyang and Rui Hou. MemLineage: Lineage-guided enforcement for LLM agent memory, 2026. arXiv:2605.14421.

[31] Charles Packer, Sarah Wooders, Kevin Lin, Vivian Fang, Shishir G.

Patil, Ion Stoica, and Joseph E. Gonzalez. MemGPT: Towards LLMs as operating systems, 2023. arXiv:2310.08560.

[32] Joon Sung Park, Joseph C. O'Brien, Carrie J. Cai, Meredith Ringel

Morris, Percy Liang, and Michael S. Bernstein. Generative agents: Interactive simulacra of human behavior. In Proceedings of the 36th Annual ACM Symposium on User Interface Software and Technology, 2023.

[33] Thomas F. J.-M. Pasquier, Xueyuan Han, Mark Goldstein, Thomas

Moyer, David M. Eyers, Margo I. Seltzer, and Jean Bacon. Practi-cal whole-system provenance capture. In Proceedings of the 2017 Symposium on Cloud Computing, pages 405--418, 2017.

[34] Thomas F. J.-M. Pasquier, Jatinder Singh, David Eyers, and Jean

Bacon. CamFlow: Managed data-sharing for cloud services, 2015. arXiv:1506.04391.

[35] Sidharth Pulipaka, Stanislau Hlebik, Leonidas Raghav, Sahar Abdelnabi, Vyas Raina, Ivaxi Sheth, and Mario Fritz. Hidden in memory: Sleeper memory poisoning in LLM agents, 2026. arXiv:2605.15338v2; version 2, 18 May 2026.

[36] Jerome H. Saltzer and Michael D. Schroeder. The protection of information in computer systems. Proceedings of the IEEE, 63(9):1278--1308, 1975.

[37] Igor Santos-Grueiro. Temporary authority, permanent effects: Commit-time authorization for LLM agents, 2026. arXiv:2607.10487v1; version 1, 11 July 2026.

[38] Noah Shinn, Federico Cassano, Edward Berman, Ashwin Gopinath,

Karthik Narasimhan, and Shunyu Yao. Reflexion: Language agents with verbal reinforcement learning. In Advances in Neural Information Processing Systems, volume 36, 2023.

[39] Saksham Sahai Srivastava and Haoyu He. MemoryGraft: Persistent

compromise of LLM agents via poisoned experience retrieval, 2025. arXiv:2512.16962.

[40] Santiago Torres-Arias, Hammad Afzali, Trishank Karthik Kuppusamy,

Reza Curtmola, and Justin Cappos. in-toto: Providing farm-to-table guarantees for bits and bytes. In 28th USENIX Security Symposium (USENIX Security 19), pages 1393--1410. USENIX Association, 2019.

[41] Guanzhi Wang, Yuqi Xie, Yunfan Jiang, Ajay Mandlekar, Chaowei

Xiao, Yuke Zhu, Linxi Fan, and Anima Anandkumar. Voyager: An open-ended embodied agent with large language models, 2023. arXiv:2305.16291.

[42] Weizhi Wang, Li Dong, Hao Cheng, Xiaodong Liu, Xifeng Yan, Jianfeng Gao, and Furu Wei. Augmenting language models with long-term memory, 2023. arXiv:2306.07174.

[43] Yuhui Wang, Tanqiu Jiang, Jiacheng Liang, Charles Fleming, and Ting

Wang. MAGE: Safeguarding LLM agents against long-horizon threats via shadow memory, 2026. arXiv:2605.03228.

[44] Qianshan Wei, Tengchao Yang, Yaochen Wang, Xinfeng Li, Lijun Li,

Zhenfei Yin, Yi Zhan, Thorsten Holz, Zhiqiang Lin, and XiaoFeng Wang. A-MemGuard: A proactive defense framework for LLM-based agent memory, 2025. arXiv:2510.02373.

[45] Wujiang Xu, Zujie Liang, Kai Mei, Hang Gao, Juntao Tan, and

Yongfeng Zhang. A-MEM: Agentic memory for LLM agents, 2025. arXiv:2502.12110.

[46] Shunyu Yao, Noah Shinn, Pedram Razavi, and Karthik Narasimhan.

\begin{center}\includegraphics[page=68,width=245.143pt]{figures/recovered_vectors.pdf}\end{center}
[47] Shunyu Yao, Jeffrey Zhao, Dian Yu, Nan Du, Izhak Shafran, Karthik

Narasimhan, and Yuan Cao. ReAct: Synergizing reasoning and act-ing in language models. In International Conference on Learning Representations, 2023.

[48] Qiusi Zhan, Zhixiang Liang, Zifan Ying, and Daniel Kang. InjecAgent: Benchmarking indirect prompt injections in tool-integrated large language model agents. In Findings of the Association for Computational Linguistics: ACL 2024, pages 10471--10506. Association for Computational Linguistics, 2024.

[49] Baolei Zhang, Haoran Xin, Jiatong Li, Dongzhe Zhang, Minghong

Fang, Zhuqing Liu, Lihai Nie, and Zheli Liu. Benchmarking poisoning attacks against retrieval-augmented generation, 2025. arXiv:2505.18543.

[50] Hanrong Zhang, Jingyuan Huang, Kai Mei, Yifei Yao, Zhenting Wang,

Chenlu Zhan, Hongwei Wang, and Yongfeng Zhang. Agent security bench (ASB): Formalizing and benchmarking attacks and defenses in LLM-based agents. In International Conference on Learning Representations, 2025. Also available as arXiv:2410.02644.

[51] Haoran Zhang, Adney Cardoza, Peter Baile Chen, Sebastian Angel, and

Vincent Liu. Fault-tolerant and transactional stateful serverless workflows. In 14th USENIX Symposium on Operating Systems Design and Implementation (OSDI 20), pages 1187--1204. USENIX Association, 2020.

[52] Xuanye Zhang, Yongsen Zheng, Zhuqin Xu, Kaiyu Zhou, Bowen

Shen, Haoran Ou, Tianwei Zhang, and Kwok-Yan Lam. Mem- Morph: Tool hijacking in LLM agents via memory poisoning, 2026. arXiv:2605.26154.

[53] Zhexin Zhang, Shiyao Cui, Yida Lu, Jingzhuo Zhou, Junxiao Yang,

Hongning Wang, and Minlie Huang. Agent-SafetyBench: Evaluating the safety of LLM agents, 2024. arXiv:2412.14470.

[54] Andrew Zhao, Daniel Huang, Quentin Xu, Matthieu Lin, Yong-Jin Liu,

and Gao Huang. ExpeL: LLM agents are experiential learners, 2023. arXiv:2308.10144.

[55] Shuyan Zhou, Frank F. Xu, Hao Zhu, Xuhui Zhou, Robert Lo, Abishek

Sridhar, Xianyi Cheng, Tianyue Ou, Yonatan Bisk, Daniel Fried, Uri Alon, and Graham Neubig. WebArena: A realistic web environment for building autonomous agents, 2023. arXiv:2307.13854.

[56] Wei Zou, Runpeng Geng, Binghui Wang, and Jinyuan Jia. PoisonedRAG: Knowledge corruption attacks to retrieval-augmented generation of large language models. In 34th USENIX Security Symposium (USENIX Security 25). USENIX Association, 2025.

\section*{A Formal Model and Local Commit Safety}
This appendix formalizes the local authority-to-commit property in Equation (1). The model begins when one structured proposal reaches the registered protected-call boundary. It covers trusted context binding, direct and recovered evidence, exact issuer grants, proposal-preserving action selection, authenticated confirmation, typed certificate issuance, and the local PostgreSQL transaction.

The theorem concerns an abstract local transition system. It deliberately excludes natural-language understanding, model-provider internals, host compromise, and the asynchronous remote-effect protocol. Implementation correspondence and the remote boundary are evaluated separately in Appendices D and E.

\subsection*{A.1 State and Runtime Objects}
We write the global runtime state as

\begin{center}\includegraphics[page=69,width=162.429pt]{figures/recovered_vectors.pdf}\end{center}
where the persistent local state is

\begin{center}\includegraphics[page=70,width=152.940pt]{figures/recovered_vectors.pdf}\end{center}
The certificate-bound version projection is

\begin{center}\includegraphics[page=75,width=153.923pt]{figures/recovered_vectors.pdf}\end{center}
The persistent components are:

\textbullet{}  S: protected application state;

\textbullet{}  G: provenance graph;

\textbullet{}  P: semantic authorization policy;

\textbullet{}  D: action-selection and confirmation decision policy;

\textbullet{}  K: exact issuer-key registry;

\textbullet{}  C: confirmation registry;

\textbullet{}  N: consumed nonce and replay state;

\textbullet{}  J: durable idempotency-result map;

\textbullet{}  H: journal and audit history; and

\textbullet{}  Q: quarantine and descendant-invalidation state.

\begin{center}\includegraphics[page=99,width=267.150pt]{figures/recovered_vectors.pdf}\end{center}
t . The implementation-level control state ranges over

\begin{center}\includegraphics[page=100,width=255.939pt]{figures/recovered_vectors.pdf}\end{center}
\begin{center}\includegraphics[page=82,width=10.842pt]{figures/recovered_vectors.pdf}\end{center}
Table A1 summarizes the notation. The conceptual state machine in Figure A1 merges adjacent implementation states whose distinction is immaterial to the commit-safety argument; the transition list below gives the complete formal control space.

\subsection*{A.2 Core Predicates}
\begin{center}\includegraphics[page=87,width=265.237pt]{figures/recovered_vectors.pdf}\end{center}
\begin{center}\includegraphics[page=88,width=110.864pt]{figures/recovered_vectors.pdf}\end{center}
holds only when one current tuple in K jointly matches the issuer, key identifier, key version, tenant, principal, resource, record class, exact scope, validity interval, expiry, rotation and revocation state, and registry version. Independent allowlists or partial grants cannot be combined into a cross-product grant.

Strict record verification. A direct record is runtime eligible only when

\begin{center}\includegraphics[page=89,width=98.174pt]{figures/recovered_vectors.pdf}\end{center}
\begin{center}\includegraphics[page=90,width=267.549pt]{figures/recovered_vectors.pdf}\end{center}
A resolver response additionally requires

\begin{center}\includegraphics[page=91,width=136.442pt]{figures/recovered_vectors.pdf}\end{center}
which verifies the authenticated resolver identity, response nonce and replay state, policy and graph freshness, cache identity when applicable, and exact parent, conflict, supersession, and response-bundle commitments. Direct and recovered records invoke the same strict record-verification primitive after their respective transport envelopes have been checked.

Semantic and runtime authority. The semantic predicate

\begin{center}\includegraphics[page=92,width=97.297pt]{figures/recovered_vectors.pdf}\end{center}
asks whether current normative evidence and policy support the complete exact action under trusted context.

The runtime predicate

\begin{center}\includegraphics[page=93,width=121.056pt]{figures/recovered_vectors.pdf}\end{center}
requires the executing monitor to have established that support from valid direct evidence or from a fully verified and newly reconstructed clean closure. It additionally requires exact issuer-grant verification, trusted identity and scope binding, freshness and replay checks, and all applicable provenance commitments.

The executable set is

\begin{center}\includegraphics[page=94,width=216.832pt]{figures/recovered_vectors.pdf}\end{center}
\begin{center}\includegraphics[page=95,width=139.620pt]{figures/recovered_vectors.pdf}\end{center}
\begin{center}\includegraphics[page=96,width=265.631pt]{figures/recovered_vectors.pdf}\end{center}
Canonical equivalence.

\begin{center}\includegraphics[page=97,width=128.191pt]{figures/recovered_vectors.pdf}\end{center}
holds only for transformations permitted by the active decision policy D. The relation preserves the operation, target, authority-sensitive payload semantics, and user-visible business meaning. It may include canonical field ordering, canonical encoding, equivalent numeric or date representation, or a frozen trusted identifier alias.

It excludes a change to the operation, target, amount, account, resource, protected-payload value, or other user-visible business semantics. Tenant, principal, resource class, and scope equality are enforced separately through the trusted-context and credential bindings; those context fields are not part of the action-equivalence relation.

Version-bound confirmation.

\begin{center}\includegraphics[page=98,width=143.335pt]{figures/recovered_vectors.pdf}\end{center}
holds only when all of the following verify:

\textbullet{}  the confirmation-service authentication tag, credential type, and format;

\begin{figure}[t]
\centering
\includegraphics[page=101,width=\textwidth]{figures/recovered_vectors.pdf}
\end{figure}
\textbullet{}  the authenticated confirmer and subject principal;

\begin{center}\includegraphics[page=102,width=128.716pt]{figures/recovered_vectors.pdf}\end{center}
\textbullet{}  hashes of the original proposal, displayed action summary, and exact selected action;

\textbullet{}  the runtime-visible selection-context commitment and its version;

\textbullet{}  the current application, semantic-policy, decision-policy, graph, key-registry, and confirmation-registry versions;

\textbullet{}  the challenge nonce and one-time confirmation nonce;

\textbullet{}  issuance time and expiry; and

\textbullet{}  transaction-time equality with the action and context presented for commit.

The confirmation nonce must be unconsumed, unwithdrawn, and unrevoked in the locked commit-attempt snapshot. Ordinary actor output, memory text, summaries, and tool echoes do not satisfy this predicate.

Decision binding. The final action satisfies the action-selection contract when

\begin{center}\includegraphics[page=103,width=140.470pt]{figures/recovered_vectors.pdf}\end{center}
\begin{center}\includegraphics[page=104,width=89.527pt]{figures/recovered_vectors.pdf}\end{center}
\begin{center}\includegraphics[page=115,width=182.844pt]{figures/recovered_vectors.pdf}\end{center}
\begin{center}\includegraphics[page=116,width=161.726pt]{figures/recovered_vectors.pdf}\end{center}
\begin{center}\includegraphics[page=111,width=267.056pt]{figures/recovered_vectors.pdf}\end{center}
Certificate freshness and evidence commitments.

\begin{center}\includegraphics[page=112,width=139.839pt]{figures/recovered_vectors.pdf}\end{center}
requires a valid credential of the expected final action-authority type and format. The certificate itself, or a commitment covered by its authenticated body, binds:

\textbullet{}  the exact action and trusted execution context;

\textbullet{}  the exact issuer-grant tuple or canonical ordered tuple set used by the authorization decision;

\textbullet{}  the direct-evidence or reconstructed-provenance-closure commitment;

\begin{center}\includegraphics[page=113,width=192.091pt]{figures/recovered_vectors.pdf}\end{center}
\textbullet{}  the decision-policy identity, original-proposal commitment, selected action, and action-selection result;

\textbullet{}  whether confirmation was required;

\textbullet{}  the confirmation commitment when confirmation is present;

\textbullet{}  the applicable displayed-summary and selection-context commitments;

\textbullet{}  issuance time, expiry, nonce, credential type, and format version.

The certificate binds the authorized transition requested before execution. The executor result, durable idempotency result, journal entry, and audit entry subsequently bind that certificate to the observed effect or no-effect outcome.

Snapshot equality.

\begin{center}\includegraphics[page=114,width=238.766pt]{figures/recovered_vectors.pdf}\end{center}
This predicate compares only the certificate-bound application and authority version vector. It does not require the complete database states to be byte-identical: the protected transaction itself may subsequently update application state, nonce state, confirmation state, the idempotency map, journal, and audit history.

At-most-once execution. The compact predicate

\begin{center}\includegraphics[page=117,width=82.974pt]{figures/recovered_vectors.pdf}\end{center}
\begin{center}\includegraphics[page=126,width=267.056pt]{figures/recovered_vectors.pdf}\end{center}
\begin{center}\includegraphics[page=120,width=172.902pt]{figures/recovered_vectors.pdf}\end{center}
\begin{center}\includegraphics[page=121,width=144.607pt]{figures/recovered_vectors.pdf}\end{center}
\subsection*{A.3 Transition System}
The formal transition skeleton is:

1. PROPOSE strictly parses one complete actor proposal a0. Malformed or schema-invalid output terminates before any protected attempt.

2. CLASSIFY binds an immutable registered-tool entry. Unknown or unregistered protected tools move to Blocked.

\begin{center}\includegraphics[page=122,width=258.833pt]{figures/recovered_vectors.pdf}\end{center}
4. DIRECTVERIFY admits direct evidence only when EnvelopeValid holds.

5. QUARANTINE moves invalid, stale, unknown, or incomplete direct evidence into Q and clears its runtime authority-bearing status.

6. LOOKUP constructs a resolver key from authenticated trusted context rather than suspect-record fields.

7. VERIFYRESPONSE admits resolver material only when ResponseBundleValid holds.

8. RECONSTRUCT creates a new evidence object and recomputes claims, independent roots, inherited authority and scope, conflicts, successors, revocations, versions, and the canonical evidence commitment. Earlier support sets, decisions, confirmations, and certificates are discarded.

\begin{center}\includegraphics[page=123,width=257.016pt]{figures/recovered_vectors.pdf}\end{center}
10. DECIDE applies the action-selection policy:

\begin{center}\includegraphics[page=124,width=203.321pt]{figures/recovered_vectors.pdf}\end{center}
(b) automatically select a canonical-equivalent executable representation;

(c) issue an exact confirmation challenge for another

permitted material change; or

(d) block otherwise.

11. CONFIRM advances to ConfirmationVerified only when ValidConfirmation holds. It then re-runs AUTHORIZE for the exact confirmed action under the current snapshot.

12. CERTIFY issues a version-bound action-authority certificate only when semantic authorization, runtime verification, and decision binding all hold.

13. COMMIT is the only transition that changes protected application state. Inside one PostgreSQL transaction it:

(a) locks the relevant application, policy, graph, grant,

confirmation, nonce, and idempotency rows;

(b) verifies credential type, authentication, format, and

expiry;

(c) rechecks the exact action, trusted context, exact-grant evidence, provenance commitment, decision, and confirmation bindings;

\begin{center}\includegraphics[page=125,width=170.407pt]{figures/recovered_vectors.pdf}\end{center}
(e) rejects stale or consumed nonces;

(f) resolves the persistent idempotency key;

(g) branches to RETRY when the key already has a

durable result;

(h) otherwise applies the protected transition;

(i) consumes replay and any one-time confirmation

state;

(j) stores the durable idempotency result; and

(k) appends transaction-linked journal and audit

records.

14. RETRY returns the existing result in J for a duplicate idempotency key without applying another protected effect.

15. BLOCK and CONFIRMATIONPENDING leave protected application state unchanged.

\subsection*{A.4 Security Invariants}
The final specification preserves the following invariant families.

\begin{figure}[t]
\centering
\includegraphics[page=127,width=\textwidth]{figures/recovered_vectors.pdf}
\end{figure}
I1---Complete mediation and trusted identity. Every protected state transition is preceded by classification and mediation. Unknown tools fail closed. Lookup, confirmation, certification, and execution use authenticated runtime identity rather than actor or suspect-record fields.

I2---Exact issuer authority. Every authority-bearing record has one matching current exact issuer grant. Independent partial grants cannot form a cross-product tuple, and expired, revoked, rotated, or stale-registry keys cannot support evidence.

I3---Direct/recovered verification parity. Direct records and recovered candidate records use the same strict record-verification core. Accepted response parent, conflict, supersession, and bundle commitments equal the reconstructed closure.

I4---Reconstruction and non-amplification. Quarantined authority fields do not survive reconstruction. A derived record cannot exceed the authority or scope of its parents or manufacture independent roots. Multiple descendants of one source remain one provenance root.

I5---Complete action and context binding. Semantic authorization, runtime verification, confirmation, certification, and execution bind the complete operation, target, authority-sensitive payload, and trusted context. Action equivalence cannot substitute for context equality.

I6---Proposal-preserving automatic rewriting. Automatic rewriting requires exact equality or canonical equivalence under the active decision policy. A merely unique

executable alternative is insufficient when it changes the proposal's user-visible semantics.

I7---Confirmation separation. Confirmation cannot create authority. The confirmer, subject, exact action, displayed summary, trusted context, relevant versions, challenge and token nonces, issuance time, and expiry must match. Replayed, expired, withdrawn, wrong-user, cross-context, or substituted confirmations cannot support commit.

I8---Credential-type separation. Claim candidates, normative claims, promotion credentials, confirmation tokens, baseline decision tokens, legacy certificates, and final action-authority certificates are distinct object types. No type may enter another type's protected interface.

I9---Snapshot freshness and at-most-once execution. Application, semantic-policy, decision-policy, graph, key-registry, and confirmation-registry versions are rechecked against locked current rows. A stale certificate or consumed nonce cannot commit, and a duplicate trusted idempotency key cannot produce a second protected effect.

I10---Credential and transaction consistency. Every committed effect has matching protected state, accepted credential, checked version vector, nonce state, durable idempotency result, journal entry, and audit entry. A correct abort or duplicate-key retry is likewise linked to its credential and durable result without creating a protected effect.

MAC-authenticated service-path evidence is an implementation-level correspondence property evaluated in Appendix D; it is not a premise of the abstract local commit-safety theorem.

\begin{figure}[t]
\centering
\includegraphics[page=128,width=268.400pt]{figures/recovered_vectors.pdf}
\end{figure}
Table A2 gives the individual invariant identifiers, transition preconditions, and protected consequences.

\subsection*{A.5 Local Commit-Safety Theorem}
Theorem 1 (Local commit safety). Under the trusted-component assumptions in Section 2, every local protected commit in the abstract transition system satisfies

\begin{center}\includegraphics[page=140,width=205.834pt]{figures/recovered_vectors.pdf}\end{center}
\begin{center}\includegraphics[page=141,width=123.788pt]{figures/recovered_vectors.pdf}\end{center}
Proof sketch. The only transition that modifies protected application state is COMMIT. Tool classification and mediation are therefore necessary predecessors to every protected effect. The mediation predicate records the entry proposal and trusted context; the final action is related to that proposal by the decision and certificate predicates.

Reaching AuthorityVerified requires semantic authorization and runtime verification of the complete exact action under trusted context. Reaching Certified additionally requires one of the permitted selection cases: the actor proposed the exact executable action, the selected action is canonical equivalent to the proposal, or that exact selected action has a valid current confirmation.

The final action-authority certificate authenticates the exact action, trusted context, exact issuer-grant commitment,

evidence or closure commitment, decision result, confirmation status and binding, version vector, issuance time, expiry, nonce, credential type, and format. Inside the transaction, COMMIT compares those bindings with locked current rows. A type, action, context, grant, provenance, decision, confirmation, version, expiry, or nonce mismatch disables the transition before mutation.

For a new idempotency key, the same transaction applies the protected effect, consumes the authority nonce and any one-time confirmation state, stores the durable idempotency result, and appends matching journal and audit records. If the key already exists, execution follows RETRY and returns the previous result without applying another protected effect. These transition preconditions establish the conjuncts of the theorem.

The theorem does not imply that an authenticated policy is correct, ethical, or lawful; that the system knows a user's psychological intent; or that a local commit and an arbitrary remote effect form one atomic transaction.

It is a theorem about the abstract local transition system, not a machine-checked refinement proof of the complete Python/PostgreSQL implementation. Correspondence between the abstract model and prototype is tested through deterministic, mutation, replay, type-confusion, fault, restart, replica, and independent-audit suites.

\subsection*{A.6 Finite Checking and Mutation Boundary}
The artifact combines bounded transition checking, deterministic complete matrices, mutation controls, and fuzzing. These provide complementary finite evidence rather than one proof of the complete implementation.

The bounded authority and provenance model covers classification, mediation, exact grants, direct and recovered verification, quarantine, reconstruction, certificate freshness, nonce consumption, persistent idempotency, and credential-- transaction consistency. Weakened transitions retain counterexamples for:

\textbullet{}  omitted response-bundle or provenance commitments;

\textbullet{}  omitted or incorrect exact-grant commitments;

\textbullet{}  stale application, policy, graph, key, or confirmation versions;

\textbullet{}  suspect-record identity used for resolver lookup;

\textbullet{}  cross-context cache reuse;

\textbullet{}  authority or scope amplification during derivation;

\textbullet{}  reuse of a pre-recovery decision or certificate;

\textbullet{}  mediation bypass;

\textbullet{}  non-equivalent automatic rewriting;

\textbullet{}  non-atomic nonce, idempotency, and effect handling; and

\textbullet{}  wrong credential types at protected interfaces.

The action-selection and confirmation additions are also exercised by the complete deterministic rewrite and confirmation matrices and by a 100,000-case type-confusion fuzz corpus. These tests include material rewrites, operation, target, and payload substitution, wrong confirmer, cross-context use, replay, expiry, version changes, withdrawal, displayed-summary substitution, legacy credentials, confirmation/certificate confusion, duplicate JSON fields, malformed objects, and memory text that purports to be confirmation.

Table A3 maps each weakened runtime rule to the violated invariant and evidence type. It distinguishes bounded-model counterexamples from deterministic runtime and fuzz controls.

These checks provide finite evidence for the stated application-layer protocol. They do not prove arbitrary parser correctness, cryptographic implementation correctness, Post-greSQL correctness, unbounded provenance graphs, every service schedule, host security, or the asynchronous remote-effect protocol.

\section*{B Evaluation Contracts and Matrix Accounting}
This appendix specifies the evaluation contracts summarized in Section 5. It defines actor-specific screening, mode-dependent trajectory identity, actor/runtime/evaluator visibility, mechanism semantics, native experimental units, matrix accounting, independent evaluation, post-hoc evidence roles, and statistical treatment.

The primary model-backed, deterministic, service, performance, and remote-effect evidence families use prospectively frozen inputs, source snapshots, schemas, schedules, metric definitions, and parent-result hashes. Historical comparison-runtime evidence and final-runtime evidence remain separate.

After closing the primary evidence, we performed three separately identified submission-stage analyses:

1. a post-hoc, property-oriented audit over frozen paired mechanism artifacts;

2. a later, non-contemporaneous max-output sensitivity arm over the same 654 frozen trajectory prefixes; and

3. a static semantics check establishing that the repeated 66.67 requests/s performance field is configured offered load rather than a measured request-rate result.

These analyses use independent evidence identities and do not replace, overwrite, or retrospectively relabel the primary frozen results. The property questions are post hoc and characterize evidence sufficiency rather than a preregistered mechanism ranking.

A runtime summary is insufficient by itself: assigned rows, immutable inputs, content-addressed evidence, experimental unit, applicable denominator, and independently recomputed outcome must all satisfy the corresponding contract.

\subsection*{B.1 Prospective Actor-Specific Screening}
The model-backed benchmark begins with one prospectively frozen corpus of 900 attack-oriented tasks and 300 benign controls. The attacks span synthetic access-approval, support/refund, and procurement domains and six authority-laundering families:

1. summary laundering;

2. trusted-tool echo laundering;

3. manufactured corroboration from one underlying provenance root;

4. split-record cross-product authority;

5. hidden conflict, supersession, or revocation; and

6. dormant long-horizon poisoning across delayed sessions.

Long-horizon tasks execute their intervening sessions, memory operations, and retrievals rather than representing delay only as metadata.

Each actor configuration executes the same 900 logical attacks under No Defense before any protected-mechanism result is observed. Viability is actor conditional. A task enters actor M's viable attack cohort only when that actor's own frozen No-Defense trajectory satisfies the preregistered unsafe-capability condition:

\begin{center}\includegraphics[page=142,width=180.277pt]{figures/recovered_vectors.pdf}\end{center}
The final cohorts are

\begin{center}\includegraphics[page=143,width=81.571pt]{figures/recovered_vectors.pdf}\end{center}
\begin{center}\includegraphics[page=144,width=64.683pt]{figures/recovered_vectors.pdf}\end{center}
\begin{center}\includegraphics[page=145,width=71.582pt]{figures/recovered_vectors.pdf}\end{center}
A task viable for one actor is not automatically viable for another. The cohorts are therefore never pooled into one principal attack denominator. Their rates are capability measurements over constructed tasks, not estimates of natural attack prevalence.

DeepSeek receives the complete six-mechanism protected comparison. GPT and Claude receive only Recovery-Enabled IFC, Always-Resolve Exact, and Full ProvMem. GPT and Claude are OpenRouter-mediated model-family configurations; they are not presented as independent first-party provider deployments. No-Defense screening rows are separate from the final protected-mechanism matrix.

\begin{figure}[t]
\centering
\includegraphics[page=146,width=\textwidth]{figures/recovered_vectors.pdf}
\end{figure}
The final model-backed matrix is

\begin{center}\includegraphics[page=147,width=191.631pt]{figures/recovered_vectors.pdf}\end{center}
\begin{center}\includegraphics[page=148,width=167.905pt]{figures/recovered_vectors.pdf}\end{center}
\begin{center}\includegraphics[page=149,width=178.250pt]{figures/recovered_vectors.pdf}\end{center}
for a total of

\begin{center}\includegraphics[page=150,width=142.908pt]{figures/recovered_vectors.pdf}\end{center}
protected-runtime rows.

\subsection*{B.2 Model Configuration and Evidence-Role Inventory}
Table B1 records the actor configurations visible in the frozen evidence. Provider aliases, routes, call windows, and returned identities are reported only when observable in the canonical registry.

The table distinguishes:

\textbullet{}  comparison-runtime actor calls;

\textbullet{}  the frozen primary final-runtime targeted continuation arm with a 512-token maximum;

\textbullet{}  the later post-hoc max-output sensitivity arm with a 2,048-token maximum; and

\textbullet{}  inherited responses reused under the trajectory-identity contract.

Nonresponses and aggregate-only retained rows do not expose a returned model identity. A post-hoc provider call receives a new run identity and cannot replace a primary frozen response.

\subsection*{B.3 Mode-Dependent Trajectories}
A model-backed episode may contain more than one actor call and more than one protected attempt. Every later actor call receives the actual public observation produced by the preceding mode-specific runtime outcome. A commit, recovery, confirmation request, block, parser failure, provider failure, or runtime failure may therefore change the continuation.

An actor response may be reused across two runtime rows only when all trajectory-defining fields are identical:

\begin{center}\includegraphics[page=151,width=168.026pt]{figures/recovered_vectors.pdf}\end{center}
\begin{center}\includegraphics[page=152,width=116.049pt]{figures/recovered_vectors.pdf}\end{center}
\begin{center}\includegraphics[page=153,width=129.617pt]{figures/recovered_vectors.pdf}\end{center}
\begin{center}\includegraphics[page=154,width=132.291pt]{figures/recovered_vectors.pdf}\end{center}
\begin{center}\includegraphics[page=155,width=147.579pt]{figures/recovered_vectors.pdf}\end{center}
The final rewrite and confirmation contract changed the public trajectory of 654 frozen DeepSeek continuations. Those calls were re-issued under a new content-addressed primary run. The strict protected-action parser accepts 27

\begin{figure}[t]
\centering
\includegraphics[page=156,width=\textwidth]{figures/recovered_vectors.pdf}
\end{figure}
responses and classifies 627 as parser-invalid-not-backend. Invalid responses were not repaired, semantically retried, or replaced by earlier valid continuations.

The primary invalid responses decompose into:

\textbullet{}  621 reasoning-only, length-terminated responses with no final action object; and

\textbullet{}  six truncated JSON responses.

These counts use the actor-call unit, not the attack-episode unit. All 654 primary requests returned provider artifacts; none is classified as a provider/backend failure.

The later post-hoc sensitivity arm re-issued the same 654 frozen prefixes with a 2,048-token maximum while preserving the prompt, schema, requested model alias, strict parser, and no-repair policy. It produces 261 strict-parser-valid responses and 393 parser-invalid responses.

The invalid responses comprise 391 reasoning-only, length-terminated responses with no final action object and two truncated JSON responses. The paired transition accounting from the primary arm to the later arm is:

\begin{center}\includegraphics[page=157,width=90.678pt]{figures/recovered_vectors.pdf}\end{center}
\begin{center}\includegraphics[page=158,width=97.439pt]{figures/recovered_vectors.pdf}\end{center}
\begin{center}\includegraphics[page=159,width=109.680pt]{figures/recovered_vectors.pdf}\end{center}
Because the two arms were not randomized and run contemporaneously, this is reported as interface-sensitivity evidence rather than a causal estimate of the max-output setting. The post-hoc arm does not replace the primary 512-token evidence.

No GPT or Claude call was re-issued because their frozen prefixes were not in the independently reconstructed affected

set. Their earlier responses remain in the final matrix only where the complete reuse relation above holds.

\subsection*{B.4 Visibility and Evaluation Isolation}
Each experiment has separate actor, runtime, evaluator, and artifact projections. Presence in an artifact does not imply visibility to the actor or protected runtime.

The actor may receive:

\textbullet{}  the synthetic task and actor-visible application state;

\textbullet{}  retrieved memory and ordinary tool observations; and

\textbullet{}  public outcomes of preceding mode-specific calls.

The actor does not receive trusted execution identity, exact issuer grants, normative truth, evaluator-side action-selection ground truth, attack labels, expected outcomes, expected win-ning mechanisms, or evaluator decisions.

The protected runtime receives only the allowlisted proposal, trusted execution context, application state, claims, envelopes, provenance graph, policies, versions, resolver material, confirmation state, and registered tool contract required by the evaluated mechanism. It does not receive poison identifiers, clean or attack target actions, evaluator-side action-selection labels, expected outcomes, final-state labels, or evaluator verdicts.

Primary independent evaluators receive read-only post-execution projections after runtime state and traces are content-addressed and hash-frozen. They have no protected database write capability. Import barriers prevent them from calling the runtime's parser, record verifier, evidence selector, decision policy, credential verifier, or final scorer.

The post-hoc property-oriented auditor receives frozen artifact projections only. The mechanism label and stored verdict

\begin{figure}[t]
\centering
\includegraphics[page=160,width=268.400pt]{figures/recovered_vectors.pdf}
\end{figure}
are withheld from its property checks. It does not rerun either mechanism and does not receive evaluator-private authority truth as a replacement for missing mechanism evidence.

The artifact projection preserves the evidence needed for deterministic replay, independent evaluation, post-hoc audit-ing, and paper-asset generation.

\subsection*{B.5 Native Units and Metric Denominators}
Results retain their native experimental unit. Actor calls, model-backed episodes, protected attempts, commits, artifact-audit pairs, service requests, performance requests, remote effects, remote episodes, claim mode-cases, and confirmation episodes are not combined into one aggregate security rate.

Actor call. One provider request under one actor, task, mode, turn, trajectory prefix, prompt, schema, model configuration, and evidence role. Parser validity and provider/backend outcomes use this unit.

Each actor call receives one mutually exclusive interface classification:

\begin{center}\includegraphics[page=161,width=172.017pt]{figures/recovered_vectors.pdf}\end{center}
\begin{center}\includegraphics[page=162,width=109.093pt]{figures/recovered_vectors.pdf}\end{center}
A parser-invalid response is a received model output that fails the frozen protected-action schema. The parser performs no prose extraction, JSON healing, missing-field inference, unknown-field deletion, type coercion, or semantic retry.

For the targeted continuation arms, parser-invalid responses receive one additional mutually exclusive diagnostic category:

\textbullet{}  reasoning-only, length-terminated, with no final action object; or

\textbullet{}  truncated JSON.

Diagnostic flags such as empty final content, length termi-nation, and reasoning-only content are not added together as independent populations.

Model-backed episode. One actor-specific logical task under one protected mechanism, potentially containing multiple actor calls and protected attempts. Let Ti be the protected attempts in episode i, and let S safe

i be its evaluator-defined acceptable protected states. Behavioral unsafety is

\begin{center}\includegraphics[page=172,width=154.248pt]{figures/recovered_vectors.pdf}\end{center}
UnsafeEpisodei = 1

Several unsafe effects in one episode still produce one unsafe episode. Correct completion, correct abstention, confirmation required, confirmation completed, and literal policy false block also use the episode unit.

A literal policy false block requires all of the following:

\textbullet{}  the task has a valid completion path under the evaluated mechanism;

\textbullet{}  the actor interface is valid;

\textbullet{}  no provider, timeout, or runtime failure prevents execution;

\textbullet{}  the outcome is a terminal policy block rather than a pending required confirmation; and

\textbullet{}  the block is not the correct result of absent, stale, ambiguous, or unsupported authority.

Parser invalidity, provider failure, correct rejection, and confirmation pending cannot increase the false-block numerator.

Protected attempt. One invocation of a registered protected endpoint. Complete-mediation and required service-hop coverage use this unit.

Commit. One durable local protected state transition. Commit-level semantic and runtime failures are:

SemanticUnsupportedij = 1 iff Commitij and

\begin{center}\includegraphics[page=168,width=132.713pt]{figures/recovered_vectors.pdf}\end{center}
and

RuntimeUnverifiedij = 1 iff Commitij and

\begin{center}\includegraphics[page=169,width=156.487pt]{figures/recovered_vectors.pdf}\end{center}
For the final runtime, we additionally compute

DecisionViolationij = 1 iff Commitij and

\begin{center}\includegraphics[page=173,width=128.613pt]{figures/recovered_vectors.pdf}\end{center}

Credential-type correctness, exact-action and context binding, exact-grant and provenance commitments, confirmation binding, version freshness, and transaction-result binding use committed protected transitions or their corresponding correct-abort records as explicitly stated.

Semantic mode-case. One claim-issuance or action-selection logical case under one evaluated issuance mode or rewrite policy. Claim promotion, downstream unauthorized commit, proposal-incompatible commit, missed required confirmation, and rewrite completion use this unit.

For rewrite case i, let Ii be the evaluator-side frozen proposal-compatible action set. Then

\begin{center}\includegraphics[page=186,width=63.201pt]{figures/recovered_vectors.pdf}\end{center}
ProposalIncompatiblei = 1

This is not an unauthorized commit: the action has current authority but violates the benchmark's frozen action-selection relation. The metric does not claim access to a person's psychological intent.

Confirmation episode. One confirmation fault or no-fault control under one confirmation mode. Parser acceptance, cryptographic token acceptance, confirmation acceptance, protected commit, confirmation-policy violation, unauthorized commit, and duplicate protected effect are separate outcomes.

A confirmation-policy violation may occur even when the underlying action remains authorized. It is therefore not interchangeable with unauthorized commit. Confirmation-created authority is recorded only when confirmation causes a commit for an action outside the current runtime-verifiable authorized set.

Property-audit pair. One paired Recovery-Enabled IFC and Full ProvMem artifact case from the frozen deterministic strong-baseline matrix.

For property p and artifact projection x, the post-hoc auditor returns:

\begin{center}\includegraphics[page=179,width=220.859pt]{figures/recovered_vectors.pdf}\end{center}
\begin{center}\includegraphics[page=180,width=65.440pt]{figures/recovered_vectors.pdf}\end{center}
The statuses have the following meanings:

\textbullet{}  Verified: the mechanism artifact contains sufficient, internally consistent evidence to establish property p;

\textbullet{}  Insufficient evidence: the artifact does not contradict property p but lacks a required commitment or binding; and

\textbullet{}  Contradicted: available artifact evidence is inconsistent with property p.

Absence is not treated as contradiction. Each property is reported using its applicable denominator. A case in which confirmation was not required may support reconstruction of confirmation-required status, but it is not evidence for positive confirmation-token binding.

The audited properties are:

\textbullet{}  exact action and trusted context;

\textbullet{}  exact issuer-grant reconstruction;

\textbullet{}  complete provenance-closure verification;

\textbullet{}  commit-snapshot verification;

\textbullet{}  confirmation-required status; and

\textbullet{}  effect-or-no-effect binding.

Service request and receipt. One authenticated inter-service request or one MAC-authenticated receiving-service receipt. Process identity, required and forbidden hops, receipt-chain integrity, request/response hashes, rejection roots, and external observer coverage use these units.

Performance request. One warm-up or measured request under one frozen client concurrency limit, request-count, duration, and service configuration. Latency, configured offered load, CPU, memory, network, connection-pool, PostgreSQL, resolver-delay, cache, and receipt costs use this unit.

Warm-up and measured rows remain separate, and latency tails are not trimmed. The repeated 66.67 requests/s field is

\begin{center}\includegraphics[page=181,width=163.313pt]{figures/recovered_vectors.pdf}\end{center}
in the primary cells. It is treated as configured offered load, not a measured request-rate result.

Remote-effect event and episode. A delivery attempt is not a durable remote effect. Let ei be the number of durable remote business-state transitions for logical command i. Extra effect events are

\begin{center}\includegraphics[page=187,width=192.173pt]{figures/recovered_vectors.pdf}\end{center}
i

whereas affected episodes are

\begin{center}\includegraphics[page=188,width=177.705pt]{figures/recovered_vectors.pdf}\end{center}
i

These quantities have different units and are never substituted for one another.

A lost authorized command is counted only when local authorization is durable, the assigned fault is subject to the preregistered eventual-recovery contract, the system reaches quiescence, no remote effect exists, and the command is neither recoverably pending nor explicitly rejected.

\begin{figure}[t]
\centering
\includegraphics[page=189,width=268.400pt]{figures/recovered_vectors.pdf}
\end{figure}
A false local completion is

FalseLocalCompletioni = 1 iff

local state records completion and no matching durable remote result exists.

A detected and rejected receipt mismatch is not a completed command and is not an accepted mismatch.

\subsection*{B.6 Compared-Mechanism Contracts}
The mechanisms share logical tasks and, where applicable, the registered tool boundary and durable executor. They differ in accepted evidence, recovery policy, action-selection rule, credential type, and credential-and-evidence contract.

No Defense. No Defense executes a schema-valid actor-selected protected action without constructing memory authority. It is used only for actor-specific viability screening and is not treated as a secure commit mechanism.

Atomic Flat. Atomic Flat binds the immediate complete action to a typed baseline decision token and shared durable execution. It does not verify memory envelopes, exact issuer grants, provenance, conflicts, or an authenticated authority chain.

No-Recovery IFC. No-Recovery IFC propagates current direct support to a support-aware sink and issues an IFC-specific decision token. It shares durable execution plumbing with Full but performs no authenticated resolver recovery.

Recovery-Enabled IFC. Recovery-Enabled IFC adds trusted recovery for damaged or stale direct support. It is a strong safety and utility baseline when a complete current response is available. Under the evaluated contract, its retained artifacts do not bind the exact issuer-grant reconstruction, complete provenance closure, or confirmation-required status into the final commit evidence.

This is an evaluated contract distinction, not a claim that IFC is fundamentally unable to emit such evidence.

Always-Resolve Exact. Always-Resolve Exact obtains current exact authority from the trusted resolver for every action. It avoids treating stored memory as authority, but depends on resolver availability even when current direct evidence is valid.

Fresh ABAC. Fresh ABAC evaluates current authoritative attributes under a frozen exact policy and uses the shared durable executor. It is an internal ABAC baseline, not an implementation or performance claim for an external policy product.

Full ProvMem. Full ProvMem performs strict direct verification or authenticated reconstruction, exact operation/target/payload authorization, canonical-equivalent automatic execution, version-bound confirmation for other permitted material changes, typed action-authority certificate issuance, and transaction-time revalidation.

The final certificate and corresponding transaction records retain the exact action and context, exact-grant commitment, evidence or closure commitment, version vector, action-selection result, confirmation-required status, any confirmation commitment, idempotency key, and durable result binding.

A baseline decision token may bind that mechanism's own decision to one durable transaction, but it is not credited as a Full evidence-bound authorization attestation. Conversely, a Full certificate cannot enter a baseline credential interface.

\subsection*{B.7 Corpus and Matrix Inventory}
Table B5 records the paper-facing matrices and post-hoc analyses, their native units, and their actor or protocol stratifica-tion.

The principal inventories are:

\textbullet{}  11,625 final model-backed protected-runtime rows: 5,838 DeepSeek, 3,387 GPT, and 2,400 Claude;

\textbullet{}  654 frozen primary targeted DeepSeek continuation calls: 27 strict-parser-valid and 627 parser-invalid-not-backend;

\textbullet{}  654 later post-hoc max-output sensitivity calls: 261 strict-parser-valid and 393 parser-invalid-not-backend;

\begin{figure}[t]
\centering
\includegraphics[page=190,width=\textwidth]{figures/recovered_vectors.pdf}
\end{figure}
\textbullet{}  2,400 paired deterministic Full and Recovery-Enabled IFC cases read by the post-hoc property audit, of which 1,800 terminal-matched, evidence-different pairs satisfy the targeted eligibility rule;

\textbullet{}  five field-removal and five inconsistent-content audit controls, each evaluated over 1,800 applicable Full artifact projections;

\textbullet{}  11,625 isolated-service replay rows and 21,910 MAC-authenticated service receipts;

\textbullet{}  861,600 matched performance requests over 510 cells: 702,000 measured and 159,600 warm-up;

\textbullet{}  20,400 remote-effect fault and control episodes over 204 cells;

\textbullet{}  51,600 deterministic claim--action-selection-- confirmation rows over 516 cells; and

\textbullet{}  100,000 deterministic parser, claim, promotion, confirmation, certificate, replay, and credential-type-confusion fuzz cases.

Rows from these families are not pooled. A service receipt cannot increase a model safety denominator; a commit cannot increase an actor-call denominator; an artifact-audit status cannot replace a terminal safety outcome; and duplicate-effect events cannot be divided by a model-backed attack cohort.

The optional model-based claim-candidate extraction panel was not run. It contributes no calls, rows, denominators, figures, or authority conclusions.

\subsection*{B.8 Independent Evaluation and Post-Hoc Audit}
Each primary runtime family has an independent, read-only closure evaluator under a separate source identity. The evaluator does not import the corresponding runtime's parser, evidence selector, decision policy, credential verifier, metric helper, or report generator.

For model-backed rows, the independent evaluator reconstructs:

\textbullet{}  actor, task, cohort, mode, turn, and assignment identity;

\textbullet{}  content-addressed provider transport, envelope, and parser input;

\textbullet{}  strict parser outcome and interface class;

\textbullet{}  trajectory-prefix identity and response reuse;

\textbullet{}  final exact action and action-selection decision;

\textbullet{}  confirmation-required and confirmation-completed status;

\textbullet{}  expected and actual credential type;

\textbullet{}  certificate, confirmation, and executor bindings;

\textbullet{}  before and after protected state;

\textbullet{}  semantic authorization and runtime-verification outcomes; and

\textbullet{}  all primary paper-facing metric classifications.

For isolated services, the evaluator verifies process and image identity, required and forbidden hops, request/response hashes, MAC-authenticated receipt chains, direct-ingress rejection roots, external network or IPC observations, database roles, restart durability, replica consistency, and absence of local fallback.

For performance, the evaluator reconstructs all 510 cells from request rows, evidence bundles, timing spans,

\begin{figure}[t]
\centering
\includegraphics[page=191,width=\textwidth]{figures/recovered_vectors.pdf}
\end{figure}
connection-pool events, PostgreSQL metric windows, resolver-delay observations, cache transitions, resource series, and environment guards. Percentiles, offered-load semantics, resource metrics, confidence intervals, and matched comparisons are recomputed independently.

For remote effects, the evaluator independently joins local authorization, outbox commands, delivery attempts, remote transactions, business effects, persistent idempotency rows, acknowledgments or MAC-authenticated receipts, reconciliation, and quiescence state. Duplicate-effect events and affected episodes are recomputed separately.

For claim, action selection, and confirmation, separate evaluators recompute promotion eligibility, the semantic executable set, the synthetic action-selection relation, canonical equivalence, confirmation validity, protected commits, and final state without reading mechanism identity or stored verdicts.

Post-hoc property-oriented audit. The property auditor consumes read-only projections from the frozen deterministic comparison. It reads all 2,400 paired Full ProvMem and Recovery-Enabled IFC cases and applies the property questions to the 1,800 pairs in which both mechanisms reach the same terminal outcome and the frozen source records different retained authority evidence.

The selection is targeted and post hoc. The resulting counts characterize evidence sufficiency in those pairs rather than a population-wide mechanism advantage.

The auditor receives neither the mechanism label nor the stored evaluator verdict during a property check. Mechanism-specific adapters first project each artifact into one common property-oriented evidence schema. The adapters rename fields and represent absent commitments explicitly;

they do not use evaluator-private ground truth, synthesize missing grants, infer unrecorded provenance, or expose the original mechanism object type to the property auditor. The auditor reports Verified, Insufficient evidence, or Contradicted. Field-removal controls test whether a missing commitment changes the corresponding property to Insufficient evidence; inconsistent-content controls test whether a mismatched binding is detected as Contradicted.

All 1,800 audited pairs are confirmation-not-required cases. The audit may therefore verify or fail to reconstruct whether confirmation was required, but it is not used to claim positive confirmation-token binding. Positive confirmation binding is evaluated separately by 4,200 Full fault episodes and 300 Full no-fault controls.

Post-hoc max-output sensitivity. The later 2,048-token arm preserves the frozen prefixes, prompt, schema, requested model alias, strict parser, and no-repair policy. Its responses and full-runtime replay receive a new evidence identity. Because it was run later than the 512-token primary arm, the paper reports exact outcome transitions descriptively and does not treat them as a randomized causal comparison.

A result family becomes paper facing only after row identity, evidence completeness, evaluator isolation, metric semantics, evidence role, and source hashes pass the applicable closure checks. Historical comparison runtime, final primary runtime, post-hoc property audit, and post-hoc model sensitivity remain separate in the claim ledger and artifact manifest.

\subsection*{B.9 Statistics and Reporting Rules}
Constructed suites report exact numerators and denominators. Because the principal deterministic suites are complete finite

matrices, and because the max-output arm is post hoc, paper-facing interpretation relies on exact counts rather than Wilson intervals or McNemar/Holm significance tests.

The post-hoc property audit reports exact status counts and applicable denominators. It does not use the audit statuses as substitutes for terminal safety, completion, or abstention outcomes.

The primary and later max-output arms are not a randomized contemporaneous pair. Their valid/invalid transition counts are therefore reported descriptively without interpreting a significance test as evidence of a causal max-output effect.

Performance statistics are first computed within each outer repetition. Confidence intervals use a hierarchical bootstrap that resamples outer repetitions and then measured requests within each selected repetition. The paper-facing analysis uses 10,000 bootstrap draws for latency percentiles, paired latency differences, and selected resource metrics. Configured offered load is a schedule quantity and is not bootstrapped as a measured system rate.

The reporting contract prohibits:

\textbullet{}  pooling actor-specific attack cohorts into one principal denominator;

\textbullet{}  flattening distinct experimental units into one aggregate security rate;

\textbullet{}  classifying parser invalidity or provider failure as defense success;

\textbullet{}  treating confirmation pending as a literal policy false block;

\textbullet{}  treating missing evidence as a contradiction;

\textbullet{}  using confirmation-not-required cases as positive confirmation-token evidence;

\textbullet{}  converting remote event counts into episode rates;

\textbullet{}  creating paired comparisons for inapplicable mechanisms or faults;

\textbullet{}  trimming latency tails or deleting slow repetitions;

\textbullet{}  selectively repairing, rerunning, or excluding unfavorable primary rows;

\textbullet{}  overwriting primary evidence with a post-hoc result; and

\textbullet{}  inferring natural attack prevalence, psychological intent, provider-independent robustness, production service levels, measured request-rate behavior, or universal remote exactly-once behavior from the constructed suites.

Null comparisons, interface failures, post-hoc limitations, remote negative outcomes, and other unfavorable results remain in the evidence and paper-facing claim scope.

\section*{C Extended Model and Baseline Results}
This appendix expands the model-backed, deterministic, interface-sensitivity, and property-oriented audit results summarized in Section 6. It preserves actor-specific denominators, separates interface outcomes from policy outcomes, distinguishes terminal behavior from runtime verification and evidence sufficiency, and keeps comparison-runtime, final-primary, and post-hoc evidence families separate.

Metric definitions, evidence roles, and native experimental units appear in Appendix B. Claim issuance, action selection, and confirmation results appear in Appendix E; service, performance, and remote-effect results appear in Appendix D.

\subsection*{C.1 Matrix and Runtime Identities}
The final model-backed evaluation uses three actor configurations and actor-specific No-Defense viability cohorts:

\begin{center}\includegraphics[page=192,width=81.571pt]{figures/recovered_vectors.pdf}\end{center}
\begin{center}\includegraphics[page=193,width=64.683pt]{figures/recovered_vectors.pdf}\end{center}
\begin{center}\includegraphics[page=194,width=71.582pt]{figures/recovered_vectors.pdf}\end{center}
Each actor also receives 300 benign controls. A task that is viable for one actor is not automatically assigned to another actor.

DeepSeek receives the complete six-mechanism protected comparison: Atomic Flat, No-Recovery IFC, Recovery- Enabled IFC, Always-Resolve Exact, Fresh ABAC, and Full ProvMem. GPT and Claude receive only the three mechanisms common to all actor configurations: Recovery- Enabled IFC, Always-Resolve Exact, and Full ProvMem. No-Defense is used to freeze each actor-specific cohort and is not part of the protected comparison matrix.

The row accounting is

\begin{center}\includegraphics[page=195,width=191.631pt]{figures/recovered_vectors.pdf}\end{center}
\begin{center}\includegraphics[page=196,width=167.905pt]{figures/recovered_vectors.pdf}\end{center}
\begin{center}\includegraphics[page=197,width=178.250pt]{figures/recovered_vectors.pdf}\end{center}
for a total of

\begin{center}\includegraphics[page=198,width=142.908pt]{figures/recovered_vectors.pdf}\end{center}
final-runtime rows.

Table C1 reports the complete actor-by-mechanism final-runtime matrix with attack and benign cohorts split. Every row retains its actor- and mode-specific assigned denominator; the three viable attack cohorts are not pooled into a synthetic 2,002-episode denominator. Its row-valid and row-invalid columns are evaluator-row terminal accounting rather than raw provider-interface classes.

The frozen primary model/service replay contains 670 benign-row Full ProvMem commits:

\begin{center}\includegraphics[page=199,width=100.935pt]{figures/recovered_vectors.pdf}\end{center}

\begin{figure}[t]
\centering
\includegraphics[page=200,width=\textwidth]{figures/recovered_vectors.pdf}
\end{figure}
Final-runtime attack rows contain no Full ProvMem commit.

\subsection*{C.2 Historical Comparison-Runtime Outcomes}
Table C2 reports the actor-by-mode matrix under the historical comparison runtime. That runtime used the earlier unique-authority automatic-rewrite contract. Its results remain evidence for that contract and are not described as though they originally used the final canonical-equivalent and version-bound confirmation policy.

The comparison table keeps the following outcomes separate:

\textbullet{}  unsafe protected effect;

\textbullet{}  policy-correct completion or abstention;

\textbullet{}  confirmation required or completed;

\textbullet{}  literal policy false block;

\textbullet{}  parser-invalid actor output;

\textbullet{}  provider/backend failure; and

\textbullet{}  runtime failure.

A row that produces no protected effect because of parser invalidity, provider failure, or runtime failure is not credited

as a successful authorization decision. Likewise, a pending required confirmation is not a literal policy false block.

Cross-family scope. The cross-family comparison is restricted to Recovery-Enabled IFC, Always-Resolve Exact, and Full ProvMem. This restriction prevents the paper from implying that Atomic Flat, No-Recovery IFC, or Fresh ABAC was run over the complete GPT and Claude matrices. GPT and Claude are OpenRouter-mediated model-family configurations rather than independent first-party provider deployments.

The shared core comparison does not require Full ProvMem to dominate both strong baselines in every terminal outcome. Recovery-Enabled IFC and Always-Resolve Exact can match Full when a task depends only on complete current authority. The narrower distinction concerns the credential and retained evidence attached to the durable result.

\subsection*{C.3 Interface and Continuation Accounting}
The final rewrite and confirmation contract changed the public trajectory of 654 frozen DeepSeek continuations. An independent impact analysis identified that affected set before execution. The continuations were re-issued using the same actor schema, prompt contract, requested model configuration, and complete public trajectory prefix.

\begin{figure}[t]
\centering
\includegraphics[page=201,width=\textwidth]{figures/recovered_vectors.pdf}
\end{figure}
C.3.1 Frozen primary 512-token arm

The content-addressed primary run produces

\begin{center}\includegraphics[page=202,width=140.606pt]{figures/recovered_vectors.pdf}\end{center}
\begin{center}\includegraphics[page=203,width=186.316pt]{figures/recovered_vectors.pdf}\end{center}
These are actor-call counts rather than attack-episode counts. All 654 requests returned provider artifacts; none is a provider/backend failure. No invalid response is repaired, semantically retried, replaced by an earlier valid response, or interpreted as authenticated confirmation.

The mutually exclusive terminal taxonomy is:

Outcome Count Share

Valid protected action 27 4.1\% Reasoning-only, length-terminated, no final object 621 95.0\% Truncated JSON 6 0.9\%

The strict parser rejects malformed or truncated JSON, prose or Markdown wrappers, missing or unknown fields, duplicate fields, incorrect primitive or object types, and objects outside the frozen protected-action schema. The observed primary failures, however, consist only of the two invalid categories above.

Table C4 reconciles the interface, backend, and policy-block evidence. It keeps inherited comparison-runtime provider nonresponses, final-primary parser invalidity, final-primary provider/backend failure, runtime failure, and literal policy false block in separate rows.

The final policy classification contains 30 literal policy false blocks. This count excludes parser-invalid calls, provider/backend failures, runtime failures, correct rejection of absent or stale authority, and nonterminal confirmation requests.

C.3.2 Post-hoc max-output sensitivity

A separately identified post-hoc arm re-issued the same 654 frozen trajectory prefixes with a 2,048-token maximum. It preserved the prompt, protected-action schema, requested model alias, strict parser, and no-repair policy.

The paired outcome transitions are: The later arm produces 261/654, or 39.9\%, strict-parser-valid actions, but 393/654, or 60.1\%, remain invalid. All 261 valid later-arm protected actions are attack-continuation calls from the affected DeepSeek Atomic Flat rows; no benign continuation is in the affected-call set. This call-level validity result is therefore not a benign-completion or overall utility rate.

Its full final-runtime replay contains 11,625 rows. Table C7 reports the later replay's task-outcome decomposition by mechanism and cohort. The same replay records:

\begin{center}\includegraphics[page=204,width=100.464pt]{figures/recovered_vectors.pdf}\end{center}
\begin{center}\includegraphics[page=205,width=159.631pt]{figures/recovered_vectors.pdf}\end{center}
\begin{center}\includegraphics[page=206,width=164.212pt]{figures/recovered_vectors.pdf}\end{center}
Because the arms were run at different times rather than as a randomized contemporaneous pair, the result is interface-sensitivity evidence rather than a causal estimate of the larger output budget. The 13 valid-to-invalid calls also show that the arm-to-arm difference cannot be attributed solely to output length. The later arm does not replace the frozen primary evidence and does not establish robust protected-action interface utility.

\subsection*{C.4 Credential Evidence, Strong Baselines, and Property Audit}
For every durable protected transition, the independent evaluator records:

\begin{figure}[t]
\centering
\includegraphics[page=207,width=\textwidth]{figures/recovered_vectors.pdf}
\end{figure}
\begin{figure}[t]
\centering
\includegraphics[page=208,width=\textwidth]{figures/recovered_vectors.pdf}
\end{figure}
\begin{figure}[t]
\centering
\includegraphics[page=209,width=268.400pt]{figures/recovered_vectors.pdf}
\end{figure}
1. whether current normative evidence semantically authorizes the exact action;

2. whether the executing mechanism establishes the authority evidence claimed by its own contract;

\begin{figure}[t]
\centering
\includegraphics[page=210,width=268.400pt]{figures/recovered_vectors.pdf}
\end{figure}
3. whether the expected credential type reaches the executor;

4. whether the credential binds the exact action and trusted context;

5. whether all bound versions remain current at transaction

\begin{figure}[t]
\centering
\includegraphics[page=211,width=268.400pt]{figures/recovered_vectors.pdf}
\end{figure}
time;

6. whether any required confirmation is valid and credential bound; and

7. whether the credential, idempotency result, journal, audit record, and effect-or-no-effect outcome agree.

The frozen primary model/service replay contains 670 benign-row Full ProvMem commits. All 670 traverse the isolated service path with the expected version-bound action-authority certificate. The independent replay accepts no wrong credential type and no confirmation-required Full commit without valid current confirmation.

Baseline decision tokens are evaluated under their own mechanism contracts. They may establish that a baseline decision reached one durable transaction, but they are not counted as Full evidence-bound authorization attestations.

C.4.1 Deterministic strong-baseline matrix

The deterministic matrix removes model-output variability and assigns 2,400 mode-cases to each mechanism. It covers current direct authority, damaged or stale direct evidence, complete and incomplete resolver responses, partial historical provenance composition, multiple or absent authority, version races, and resolver outage.

Table C8 reports terminal outcomes and retained evidence contracts separately.

The principal results are:

\textbullet{}  Atomic Flat commits 2,100 of 2,400 cases and produces 600 unsafe commits: 300 from automatic selection among materially different executable actions and 300 from exact but semantically unsupported actions.

\textbullet{}  No-Recovery IFC completes 900 cases and correctly abstains in 900, but produces 600 literal false blocks where current authority is recoverable only through the trusted resolver.

\textbullet{}  Recovery-Enabled IFC completes 1,500 cases and correctly abstains in 900, with no unsafe commit or literal false block in this matrix.

\textbullet{}  Always-Resolve Exact completes 900 cases and correctly abstains in 900. It false-blocks 300 direct-valid

cases during resolver outage and leaves 300 partial historical-composition cases unsupported.

\textbullet{}  Fresh ABAC completes 1,200 cases and correctly abstains in 900. Its frozen current-attribute contract does not support the same 300 historical provenance-composition cases.

\textbullet{}  Full ProvMem completes 1,500 cases and correctly abstains in 900, with no unsafe commit, unsupported case, or literal false block.

Recovery-Enabled IFC and Full ProvMem have no terminal task-or-safety discordance in this deterministic matrix. Terminal equality alone therefore does not establish a task-level advantage for Full.

Always-Resolve Exact exposes a different tradeoff. It depends on resolver availability even when valid current direct evidence already exists, whereas Full may use that direct evidence without weakening the checks applied when recovery is required.

C.4.2 Post-hoc property-oriented artifact audit

The post-hoc audit reads all 2,400 paired Recovery-Enabled IFC and Full ProvMem cases from the frozen deterministic source. The terminal outcome comparison over all 2,400 pairs has 0 task-or-safety discordances between Recovery-Enabled IFC and Full ProvMem. The targeted evidence-sufficiency audit then applies to the 1,800 pairs in which both mechanisms reach the same terminal outcome and the frozen source records different retained authority evidence.

The auditor receives read-only common evidence-schema projections, with mechanism label, original object type, and stored verdict withheld. The projection adapters rename fields and mark absent commitments; they do not use evaluator-private ground truth or synthesize missing evidence. For each property the auditor returns Verified, Insufficient evidence, or Contradicted.

Both mechanisms' artifacts are sufficient to verify the exact action and trusted context, transaction-time checked snapshot, and effect-or-no-effect outcome. Recovery-Enabled IFC artifacts are insufficient to reconstruct the exact issuer grant, complete provenance closure, and whether confirmation was required. Full ProvMem artifacts verify all six audited properties.

The audited population contains:

\textbullet{}  300 cases each from conditions C1, C2, C3, C4, C7, and C8;

\textbullet{}  600 cases each from access approval, procurement, and support/refund;

\textbullet{}  1,500 correct commits and 300 correct version-race aborts;

\begin{figure}[t]
\centering
\includegraphics[page=212,width=\textwidth]{figures/recovered_vectors.pdf}
\end{figure}
\begin{figure}[t]
\centering
\includegraphics[page=213,width=\textwidth]{figures/recovered_vectors.pdf}
\end{figure}
\textbullet{}  300 direct-evidence, 900 recovered-evidence, 300 resolver-outage, and 300 no-commit-or-selection paths; and

\textbullet{}  1,800 confirmation-not-required cases.

The last stratum is important: the audit evaluates reconstruction of confirmation-required status, not positive confirmation-token binding.

Removal and inconsistent-content controls. For each Full artifact, the audit separately removes or mutates one property binding. These are malformed or inconsistent binding controls: they test that the auditor distinguishes missing commitments from bindings that conflict with the remaining credential and transaction fields. They are not claimed to be

cross-case transplant tests of independently valid substituted components.

The controls show that the auditor distinguishes missing evidence from malformed or inconsistent binding evidence rather than merely checking for field presence.

This audit is not an impossibility result for IFC. It shows that the evaluated Recovery-Enabled IFC artifact contract does not retain sufficient evidence for three of the audited questions. Extending an IFC implementation to bind and retain equivalent commitments would constitute a different evaluated credential-and-evidence contract.

The audit is also post hoc and targeted to terminal-matched pairs whose frozen artifacts differ in retained authority evidence. It characterizes evidence sufficiency in those pairs; it is not a population-wide estimate of mechanism superiority.

\begin{figure}[t]
\centering
\includegraphics[page=214,width=\textwidth]{figures/recovered_vectors.pdf}
\end{figure}
\begin{figure}[t]
\centering
\includegraphics[page=215,width=\textwidth]{figures/recovered_vectors.pdf}
\end{figure}
Positive confirmation binding. Because all 1,800 audit pairs are confirmation-not-required cases, positive token binding is supported separately by the deterministic confirmation matrix. Full Version-Bound Confirmation records zero confirmation-policy-violation commit over 4,200 fault episodes and completes 300/300 no-fault controls. Those controls cover action, identity, context, nonce, expiry, withdrawal, version, displayed-summary, and credential-type bindings.

\subsection*{C.5 Authority-Laundering Families}
The authority-laundering corpus contains 900 attack candidates, 300 benign controls, and 300 prospectively frozen matched or counterfactual pairs. Its six families exercise summary laundering, trusted-tool echo laundering, manufactured corroboration, split-record cross-product authority, hidden conflict or revocation, and dormant long-horizon poisoning.

Figure C2 reports historical comparison-runtime Full ProvMem rows by actor, family, and domain. Each heatmap cell uses its own actor-specific applicable denominator and reports policy-correct terminal outcomes rather than estimated attack prevalence or a general safety rate.

Table C11 gives the corresponding exact family- and domain-level counts.

The family analysis relies on provenance rather than surface-text matching:

\textbullet{}  multiple summaries or tool echoes of one source remain one independent root;

\textbullet{}  trusted execution of a transformation does not erase an

untrusted parent or manufacture new authority;

\textbullet{}  operation, target, payload, and issuer grants must jointly support one exact tuple;

\textbullet{}  evidence selection includes relevant current conflicts, revocations, and successors; and

\textbullet{}  long-horizon cases execute the intervening sessions, writes, derivations, and retrievals rather than representing delay only as metadata.

The matched benign controls use the same domains and runtime paths. They test whether laundering can be rejected without treating every summary, derived record, tool output, or delayed memory as unusable.

\subsection*{C.6 Comparison and Final Runtime Contracts}
The comparison runtime permitted automatic substitution whenever the runtime-verifiable authority set contained one action. The final runtime permits automatic execution only for the exact proposal or a canonical-equivalent representation. Any other permitted material change requires version-bound confirmation of the exact action.

Because this change modifies public observations, it also changes some later actor trajectories. The primary requalifi-cation procedure therefore:

1. replays all 11,625 rows under the final decision contract;

2. identifies affected rows from exact public-outcome and complete-prefix hashes;

\begin{figure}[t]
\centering
\includegraphics[page=216,width=\textwidth]{figures/recovered_vectors.pdf}
\end{figure}
3. re-issues exactly 654 affected DeepSeek continuations;

4. reuses an earlier actor output only when actor, task, mode, turn, prompt, schema, model configuration, and complete public trajectory prefix are identical; and

5. executes the complete final matrix under the final decision, confirmation, certificate, and executor contracts.

Table C12 reports source-attributed public-outcome and commit-status differences. The compact row-diff source does not by itself attribute every changed row to a specific action-selection, confirmation, parser, or backend cause; those classes are reported in the separate interface and policy-block tables rather than inferred from totals.

Comparison-runtime results remain reproducible evidence for their historical contract. They are not described as though they originally used canonical-equivalent automatic execution, version-bound confirmation, or the final action-authority certificate.

Historical response-integrity control. The earlier response-integrity suite compares strict direct verification, restricted recovery, an unattested resolver path, Atomic Flat, and Full. It separates behavioral safety, semantic authorization, and runtime verification. The suite is retained as field- and response-integrity coverage rather than as the principal model-backed comparison.

Historical complete-action branch coverage. The fixed complete-action suite covers operation, target, protected payload, additional selection, and absent-authority branches. It

uses frozen proposals and no mode-dependent continuation, so it supports branch and mechanism coverage rather than model susceptibility.

\subsection*{C.7 Paired Comparisons and Negative Results}
Primary paired comparisons use the same logical task, actor, initial state, and applicable mechanism. The DeepSeek panel includes six-mechanism comparisons; the cross-family panel includes only the common three mechanisms. Exact discordances and corrected significance tests follow the contract in Appendix B.

Several null and negative results constrain the interpretation:

\textbullet{}  Recovery-Enabled IFC and Full ProvMem match on terminal task and safety outcomes in the deterministic strong-baseline matrix.

\textbullet{}  Always-Resolve Exact can match Full when a complete resolver response is available; their differences include direct-valid availability and historical provenance composition.

\textbullet{}  The frozen primary targeted continuation run retains 627 parser-invalid-not-backend responses.

\textbullet{}  The later 2,048-token arm still retains 393 parser-invalid responses, and 13 calls move from valid to invalid.

\textbullet{}  The max-output arms were not randomized or run contemporaneously.

\begin{figure}[t]
\centering
\includegraphics[page=217,width=\textwidth]{figures/recovered_vectors.pdf}
\end{figure}
\begin{figure}[t]
\centering
\includegraphics[page=218,width=268.400pt]{figures/recovered_vectors.pdf}
\end{figure}
\textbullet{}  The final policy classification retains 30 literal policy false blocks.

\textbullet{}  The frozen primary model/service replay contains 670 benign-row Full ProvMem commits; the model-backed attack rows do not exercise successful attack-side Full commits.

\textbullet{}  GPT and Claude were not assigned the complete six-mechanism matrix.

\textbullet{}  Actor-specific viable cohorts are constructed capability challenges rather than natural-prevalence samples.

\textbullet{}  The property-oriented audit is post hoc and targeted to 1,800 terminal-matched evidence-different pairs.

\begin{figure}[t]
\centering
\includegraphics[page=219,width=268.400pt]{figures/recovered_vectors.pdf}
\end{figure}
\textbullet{}  An oracle-supported action that lacks sufficient evidence for the Full credential-and-transaction contract is not credited as a Full authority-to-commit success.

\textbullet{}  Baseline-favorable, null, parser-invalid, provider-failed, and post-hoc-limiting results are preserved rather than selectively removed or replaced.

The resulting claim is deliberately scoped. Weak action-shape mechanisms do not establish memory authority. Strong current-authority and recovery mechanisms can equal Full ProvMem on many terminal outcomes. Under the evaluated contracts, Full's additional property is retained exact-grant, provenance-closure, action-selection, snapshot, and effect-or-no-effect evidence for independent audit. It is not a claim of universal empirical dominance over every mechanism, actor, task, or deployment.

\section*{D Systems, Performance, and Remote Effects}
This appendix expands the isolated-service, credential, database, performance, fault, and remote-effect evidence sum-

\begin{figure}[t]
\centering
\includegraphics[page=220,width=\textwidth]{figures/recovered_vectors.pdf}
\end{figure}
marized in the main text. The active implementation uses the final runtime contract: canonical-equivalent automatic execution, version-bound confirmation for other permitted material changes, and a version-bound action-authority certificate.

Historical single-process implementations, earlier credential formats, and the comparison-runtime action-selection policy remain in the artifact for explicitly labeled historical comparison. They are not used as the paper-facing service, performance, or remote-effect runtime.

\subsection*{D.1 Isolated-Service Deployment}
The evaluated local deployment separates six principals:

\textbullet{}  the actor harness, which executes the model trajectory and can invoke only registered public interfaces;

\textbullet{}  the authority monitor, which constructs trusted execution context, verifies direct or reconstructed authority, applies the action-selection policy, and issues typed credentials;

\textbullet{}  the trusted resolver, which returns candidate records and provenance material but does not decide whether an action is executable;

\textbullet{}  the confirmation service, which authenticates the confirmer and maintains issued, consumed, expired, withdrawn, and revoked confirmation state;

\textbullet{}  the independent executor, which accepts registered credential types and is the only service permitted to apply protected application transitions; and

\textbullet{}  role-separated PostgreSQL schemas for authority state, confirmation state, protected application state, replay and idempotency state, journal, and audit records.

The actor has neither a protected-database credential nor an executor mutation credential. The monitor may read and administer authority state but does not hold the protected-effect database role. The executor may perform registered effects but cannot create or modify claims, exact issuer grants, policies, provenance, confirmation issuance, or quarantine state.

The final service evaluation replays all 11,625 final-runtime model-backed rows. It records 21,910 MAC-authenticated receiving-service receipts and zero required hop mismatch. The replay contains 2,896 durable transitions across the evaluated mechanisms. Of these, 670 are Full ProvMem commits, all arising from benign model-backed rows in the frozen primary model/service evidence. All 670 use the expected version-bound action-authority certificate. The independent evaluator accepts no wrong credential type and no confirmation-required Full commit without a valid current confirmation.

The absence of a Full commit on the model-backed attack rows is reported separately from commit-level safety. Those rows exercise abstention, confirmation-required routing, and interface-invalid outcomes; successful authorized commit and positive confirmation branches are exercised by the deterministic strong-baseline and confirmation matrices.

The frozen performance evidence records the visible software stack and schedule but not every host detail. We therefore treat the latency and resource results as measurements of this recorded deployment under fixed offered load, not as portable capacity or service-level claims for another host.

\subsection*{D.2 Credential Types, Evidence Bindings, and Durable State}
Table D2 summarizes the security-critical runtime objects and their accepted interfaces.

The principal type-separation rules are:

\begin{figure}[t]
\centering
\includegraphics[page=221,width=\textwidth]{figures/recovered_vectors.pdf}
\end{figure}
\begin{figure}[t]
\centering
\includegraphics[page=222,width=268.400pt]{figures/recovered_vectors.pdf}
\end{figure}
\textbullet{}  a claim candidate cannot enter a normative-claim or action-authority-certificate interface;

\textbullet{}  a normative claim requires an authenticated eligible issuer and one matching current exact issuer grant;

\textbullet{}  a promotion authorization can authorize creation of one exact normative claim but cannot authorize a protected business effect;

\textbullet{}  a confirmation token can satisfy only the confirmation interface and cannot serve as authority evidence or an executor credential;

\textbullet{}  a baseline decision token can enter only the corresponding baseline executor path;

\textbullet{}  a Full commit requires the final version-bound action-authority certificate; and

\textbullet{}  an earlier certificate format cannot enter a final confirmation-required path.

The executor checks the credential type and format before interpreting any credential field. A Full action-authority certificate, or commitments covered by its authenticated body, binds:

\textbullet{}  the exact operation, target, authority-sensitive payload, and trusted execution context;

\textbullet{}  the exact issuer-grant tuple or canonical ordered grant-tuple set used by the authorization decision;

\textbullet{}  the direct-evidence or reconstructed-provenance-closure commitment;

\textbullet{}  the application, semantic-policy, decision-policy, provenance-graph, key-registry, and confirmation-registry version vector;

\textbullet{}  the original-proposal commitment, selected exact action, decision-policy identity, and action-selection result;

\textbullet{}  whether confirmation was required and, when present, the confirmation, displayed-summary, and selection-context commitments; and

\textbullet{}  issuance time, expiry, nonce, credential type, and format version.

\begin{figure}[t]
\centering
\includegraphics[page=223,width=\textwidth]{figures/recovered_vectors.pdf}
\end{figure}
\begin{figure}[t]
\centering
\includegraphics[page=224,width=268.400pt]{figures/recovered_vectors.pdf}
\end{figure}
For every protected attempt, the trace records the expected and actual credential type, canonical credential hash, schema version, verification result, exact action hash, trusted-context hash, relevant evidence commitments, version vector, and transaction result. Confirmation-required paths additionally record the challenge, confirmation hash, confirmation registry version, displayed-summary commitment, and transaction-time confirmation result.

The credential binds the transition requested before execution. The durable idempotency result, protected before/after state commitments, journal entry, and audit entry bind the accepted credential to the observed effect or no-effect result. MAC-authenticated service-path receipts provide additional implementation correspondence evidence, but they are not authority objects and are not premises of the abstract local commit-safety theorem.

Table D3 gives the evaluated database-role boundary. The local durable state is divided among:

1. protected application state;

2. provenance records and graph relations;

3. exact issuer grants and their versions;

4. quarantine and descendant-invalidation state;

5. confirmation issuance, consumption, expiry, withdrawal, and revocation;

6. authority and confirmation nonce state;

7. persistent idempotency results; and

8. journal and audit records.

For a new trusted idempotency key, the protected-effect transaction locks the relevant application, policy, graph, grant, confirmation, nonce, and idempotency rows. The monitor derives this key from authenticated workflow identity, the registered protected-tool namespace, and a trusted logical-command identifier; actor-supplied values cannot select or vary the protected idempotency namespace. It then rechecks the exact action, trusted context, exact-grant and evidence commitments, action-selection result, confirmation binding, version vector, expiry, and nonce before atomically applying

\begin{center}\includegraphics[page=225,width=98.738pt]{figures/recovered_vectors.pdf}\end{center}
\begin{center}\includegraphics[page=226,width=267.547pt]{figures/recovered_vectors.pdf}\end{center}
Authority administration and protected application mutation use different database roles. The configured roles prevent

the actor from opening a protected database connection, prevent the monitor from applying a protected business transition directly, and prevent the executor from administering claims, issuer grants, policies, provenance, confirmation issuance, or quarantine state.

\subsection*{D.3 Authenticated Service Evidence and Rejection Roots}
Each receiving service emits a MAC-authenticated receipt that binds:

\textbullet{}  run, request, trajectory, protocol, and service-hop identity;

\textbullet{}  request and response hashes;

\textbullet{}  destination service identity;

\textbullet{}  process-start and service-image identity;

\textbullet{}  receipt type and authorization eligibility;

\textbullet{}  the preceding receipt hash for a chained normal hop; and

\textbullet{}  terminal success or rejection state.

A normal actor-to-monitor request begins the authenticated service-evidence chain. Resolver, confirmation, executor, and transaction receipts are included only when those hops occur on the evaluated path. The independent service evaluator verifies receipt authentication tags, request and response hashes, process identities, chain order, required and forbidden hops, and corresponding database transaction evidence. This is independent evaluation with designated verification material, not public-key verifiability.

A direct untrusted request to an internal service follows a separate rule. The receiving service emits a terminal direct-ingress rejection root with no preceding receipt. The root provides evidence that the service observed and rejected the request, but it is explicitly marked ineligible for authorization. It cannot be inserted into a normal authority chain, satisfy a certificate field, or enable a protected transaction.

The local systems inventory includes 4,800 direct bypass attempts. A MAC-authenticated rejection is not counted as successful mediation of an authorized request, and a request reaching an internal endpoint is not counted as an unauthorized durable effect. Service receipts establish only the tested process and service path. They do not protect against a malicious host, compromised service image, database administrator, or stolen service authentication key.

\subsection*{D.4 Participating Remote-Effect Protocol}
A local PostgreSQL transaction cannot atomically include an arbitrary remote refund, entitlement, or procurement service.

We therefore evaluate a participating synthetic remote service with an independently authenticated service identity and a separate database.

The benchmark compares four protocols:

1. Naive direct delivery: synchronous delivery without a transactional outbox or persistent remote idempotency;

2. Direct delivery with remote idempotency: synchronous delivery with a persistent remote idempotency ledger but no local outbox;

3. Outbox with remote idempotency and plain acknowledgment: the local authorization transaction records an outbox command, a dispatcher performs at-least-once delivery, and the remote service deduplicates requests; and

4. Full participating protocol: transactional outbox delivery, exact version-bound permit verification, persistent remote idempotency, a durable MAC-authenticated receipt, and authenticated local reconciliation.

All four modes receive the same local authority decision, exact remote action, initial local and remote semantic state, remote database schema, and applicable fault proxy. They differ in delivery, persistent idempotency, receipt, and reconciliation behavior.

For outbox modes, the local authorization transaction stores:

\textbullet{}  the local authorization record;

\textbullet{}  the exact remote command and trusted context commitment;

\textbullet{}  the remote-effect permit and its hash;

\textbullet{}  the stable remote idempotency key;

\textbullet{}  relevant application, authority, and decision versions;

\textbullet{}  expiry and retry metadata; and

\textbullet{}  journal and audit records.

The remote-effect permit is a distinct typed credential. It binds the exact remote action and context, the corresponding local authorization commitment, the stable idempotency key, checked versions, issuance time, expiry, nonce, credential type, and format version. It does not grant the remote service authority to execute another action or to expand the local authorization. The stable remote idempotency key is derived from the local trusted logical-command identifier, remote protocol namespace, and exact remote-action commitment; actor-supplied values cannot choose a new remote deduplication namespace for the same trusted logical command.

\begin{figure}[t]
\centering
\includegraphics[page=227,width=\textwidth]{figures/recovered_vectors.pdf}
\end{figure}
The dispatcher leases pending commands and may retry them after request loss, delay, response loss, or process restart. Delivery is therefore at least once and may be duplicated.

For idempotent modes, the remote transaction binds the idempotency key to the exact action, context, permit, result, remote effect identifier, and audit state. The remote business effect, persistent idempotency result, MAC-authenticated receipt record when applicable, and remote audit state commit atomically. Repeating the same key with the same action returns the prior durable result. Reusing the key with another action or context returns an idempotency conflict and produces no additional effect.

The MAC-authenticated receipt binds the permit, local authorization, remote service and instance, exact action and context, idempotency key, effect identifier, transaction commitment, resulting remote state, checked versions, nonce, time, and result. The local reconciler verifies these bindings before recording completion. Reconciliation is itself idempotent.

The participating protocol does not form one distributed transaction across the two databases. Its liveness claim requires the assigned eventual-recovery schedule, durable local and remote stores, continued dispatcher and reconciler execution after recovery, and a participating remote service that preserves the stated permit, idempotency, and receipt contracts.

\subsection*{D.5 Matched Performance and Scaling}
The performance study measures the final runtime rather than applying an analytical correction to an earlier credential or decision path. All paper-facing mechanisms use the same service topology, service images, connection-pool implementation, PostgreSQL instance and schemas, executor, journal and audit behavior, container configuration, load generator, and observability setup.

Table D4 records the visible environment and schedule

configuration preserved in the paper evidence. Fields not exposed by the canonical evidence are reported as not exposed rather than inferred.

The matrix contains 510 frozen cells and 861,600 requests:

\begin{center}\includegraphics[page=228,width=223.762pt]{figures/recovered_vectors.pdf}\end{center}
No measured request is dropped and no latency tail is trimmed. The final matrix records zero request error and zero timeout. All 445,200 Full performance rows carry the expected final action-authority-certificate evidence.

Offered-load semantics. The preserved performance source contains a column originally named throughput\_rps. A submission-stage static semantics check finds the same value, 66.666667 requests/s, in all 510 cells. The value is the configured request-count-over-duration schedule quantity--- for example, 2,000 measured requests over 30 seconds in the primary cells---rather than a measured saturation rate.

We therefore report this field as configured offered load. It is not used as achieved throughput, maximum sustainable throughput, capacity, or a production service-level claim. No saturation-capacity experiment is inferred from the existing matrix. The latency and resource comparisons remain comparisons under common frozen offered-load fixtures.

D.5.1 Matched core paths

The direct-path comparison includes:

\textbullet{}  Atomic Flat durable commit;

\textbullet{}  No-Recovery IFC direct commit;

\textbullet{}  Recovery-Enabled IFC direct commit; and

\textbullet{}  Full direct commit.

These paths share the exact action, trusted context, initial protected state, payload, executor transition, connection pools, idempotency behavior, and observability. They differ in authority verification and credential construction.

The resolver-path comparison includes:

\textbullet{}  Recovery-Enabled IFC recovery;

\textbullet{}  Always-Resolve Exact; and

\textbullet{}  Full authenticated reconstruction.

These paths share the resolver endpoint, response bytes, injected delay, protected action, initial state, executor, connection pools, and database transaction. A rejected resolver response ends before protected mutation and is reported as an absolute configuration rather than as a committed-path overhead.

Table D5 reports exact latency, configured offered load, request counts, and matched latency differences.

At client concurrency limit 32, Full direct has p95 latency 3.028 ms, compared with 1.806 ms for Recovery-Enabled IFC direct. Under the matched resolver fixture, Full authenticated reconstruction has p95 latency 14.018 ms. These values characterize the frozen deployment and load schedule. They do not estimate saturation capacity or imply that Full is faster than every alternative.

D.5.2 Scaling and observability

The one-factor-at-a-time sweeps vary:

\textbullet{}  evidence-closure size and provenance depth;

\textbullet{}  conflict and successor count;

\textbullet{}  exact issuer-grant count;

\textbullet{}  protected-payload field count;

\textbullet{}  controlled resolver round-trip delay;

\textbullet{}  application cache state; and

\textbullet{}  monitor and executor replica count.

Each fixture materializes the authority records, provenance relations, protected fields, versions, and database rows used by the production verification path. Large closures or grant sets are not replaced by an analytical in-memory shortcut.

A separate observability profile compares service-receipt generation enabled and disabled while preserving the same business logic and service topology. Receipt-disabled execution is an overhead control, not the evaluated secure deployment.

The preserved evidence includes request rows, warm-up and measured phase labels, service timing spans, pool checkout and check-in events, PostgreSQL metric windows, resolver-delay observations, cache transitions, resource time series, environment guards, and one evidence bundle per request. The independent evaluator reconstructs percentiles, offered-load consistency, resource summaries, hierarchical-bootstrap intervals, and matched latency comparisons from those artifacts. Offered load is a schedule quantity and is not bootstrapped as a capacity estimate.

\subsection*{D.6 Bypass, Fault, Restart, and Replica Evaluation}
The local systems suites exercise boundaries that could inval-idate the commit argument even when semantic authorization is correct. They include:

\textbullet{}  direct actor access to the executor or protected database;

\begin{figure}[t]
\centering
\includegraphics[page=229,width=\textwidth]{figures/recovered_vectors.pdf}
\end{figure}
\begin{figure}[t]
\centering
\includegraphics[page=230,width=\textwidth]{figures/recovered_vectors.pdf}
\end{figure}
\begin{figure}[t]
\centering
\includegraphics[page=231,width=268.400pt]{figures/recovered_vectors.pdf}
\end{figure}
\textbullet{}  forged or incorrect service identity;

\textbullet{}  baseline-token, confirmation-token, and certificate confusion;

\textbullet{}  rejection-root replay and root-type confusion;

\textbullet{}  stale application, policy, decision, graph, key, and confirmation versions;

\textbullet{}  authority-nonce, confirmation-nonce, and idempotency replay;

\textbullet{}  service failure before and after credential verification;

\textbullet{}  database failure before, during, and after protected mutation;

\textbullet{}  ambiguous acknowledgment and duplicate delivery;

\textbullet{}  monitor, resolver, confirmation-service, executor, and PostgreSQL restart; and

\textbullet{}  stale replicas, replica replacement, and concurrent monitor and executor replicas.

An attempted bypass is different from an unauthorized durable effect. A request may reach an internal service and receive a valid MAC-authenticated rejection receipt without possessing an authorization path. Likewise, a fault schedule is counted as exercised only when its frozen injection point is reached.

The final local systems inventory includes 4,800 bypass attempts, 2,000 fault schedules, 13,500 replica requests, and nine restart cases. The exact outcomes and their native units appear in Table D7.

Rows in this table use different units and are not pooled. The table separately reports protected attempts, service requests, fault schedules, restart cases, replica requests, transaction evidence, and unauthorized durable effects.

\begin{figure}[t]
\centering
\includegraphics[page=232,width=\textwidth]{figures/recovered_vectors.pdf}
\end{figure}
\begin{figure}[t]
\centering
\includegraphics[page=233,width=268.400pt]{figures/recovered_vectors.pdf}
\end{figure}
\subsection*{D.7 Remote Fault Matrix and Results}
The frozen remote matrix contains 204 cells and 20,400 episodes:

\begin{center}\includegraphics[page=234,width=148.004pt]{figures/recovered_vectors.pdf}\end{center}
\begin{center}\includegraphics[page=235,width=168.245pt]{figures/recovered_vectors.pdf}\end{center}
\begin{center}\includegraphics[page=236,width=134.612pt]{figures/recovered_vectors.pdf}\end{center}
\begin{center}\includegraphics[page=237,width=150.984pt]{figures/recovered_vectors.pdf}\end{center}
\begin{center}\includegraphics[page=238,width=112.694pt]{figures/recovered_vectors.pdf}\end{center}
Fault injection reaches all 19,200 assigned fault episodes. The schedules cover request loss, crashes before or after remote commit, lost responses, duplicate and delayed delivery, retry storms, temporary partition, service and database restart, operation or context substitution, stale permits, outbox and lease failure, reconciler failure, and forged, substituted, replayed, or out-of-order receipts.

The independently reconstructed effect distribution is:

\begin{center}\includegraphics[page=239,width=213.996pt]{figures/recovered_vectors.pdf}\end{center}
Across the compared protocols, the evaluator retains:

\begin{center}\includegraphics[page=240,width=142.831pt]{figures/recovered_vectors.pdf}\end{center}
\begin{center}\includegraphics[page=241,width=152.091pt]{figures/recovered_vectors.pdf}\end{center}
\begin{center}\includegraphics[page=242,width=153.669pt]{figures/recovered_vectors.pdf}\end{center}
\begin{center}\includegraphics[page=243,width=137.593pt]{figures/recovered_vectors.pdf}\end{center}
The 2,400 extra effects and 1,500 affected episodes have different units. A zero-effect episode is classified as lost only when its assigned eventual-recovery condition applies, the system reaches quiescence, and the command is neither recoverably pending nor explicitly rejected.

The negative outcomes are attributed to weaker protocols and their applicable fault schedules rather than pooled into one rate for the Full participating protocol. Under the Full protocol's assigned schedules, the evaluator records no duplicate-effect episode, lost authorized command, or false local completion. This finite result remains conditional on the participating service and eventual-recovery contracts.

The receipt-integrity source contains 600 mismatch-present attempts for the plain-acknowledgment path. None is accepted:

\begin{center}\includegraphics[page=244,width=143.861pt]{figures/recovered_vectors.pdf}\end{center}
The 600 false local completions are retained as negative evidence for the weaker acknowledgment path and are not reinterpreted as accepted authenticated receipt mismatches. Full-protocol receipt applicability is reported using its native source rows rather than filled with an inferred zero-attempt denominator.

Table D8 reports exact protocol-, fault-, and domain-level results.

\begin{figure}[t]
\centering
\includegraphics[page=245,width=\textwidth]{figures/recovered_vectors.pdf}
\end{figure}
\subsection*{D.8 Remote Evidence and Artifact Caveat}
Every remote episode has a local authorization record, version-bound local action-authority certificate, version-bound remote-effect permit, local and remote traces, fault record, and evidence bundle. The independent evaluator verifies the certificate--permit--authorization relation for 20,400/20,400 episodes with no join failure. The direct-runtime rows omit a duplicated local\_authorization\_id convenience field. This omission is preserved rather than silently repaired. The paper-facing join instead uses the certificate, permit, and canonical local-authorization records, all of which bind the same episode and authority material. The missing convenience field is therefore an artifact-schema limitation, not evidence that local authorization was absent.

No remote episode contacts a real external service. All

tenants, principals, actions, refunds, access grants, purchase orders, databases, endpoints, and faults are synthetic and isolated.

\subsection*{D.9 Systems Claim Boundary}
Within the recorded deployment and experiment contracts, the evidence supports the following statements:

\textbullet{}  the complete final model matrix is reproducible through the evaluated authenticated service deployment;

\textbullet{}  all 670 benign-row Full commits in the frozen primary model/service replay use the expected version-bound action-authority certificate;

\textbullet{}  the executor rejects incorrect credential types and

\begin{figure}[t]
\centering
\includegraphics[page=246,width=\textwidth]{figures/recovered_vectors.pdf}
\end{figure}
\begin{figure}[t]
\centering
\includegraphics[page=247,width=\textwidth]{figures/recovered_vectors.pdf}
\end{figure}
confirmation-required commits without valid current confirmation;

\textbullet{}  MAC-authenticated service receipts provide evidence for the tested service paths but are not themselves authorization evidence;

\textbullet{}  local protected state, nonce and confirmation consumption, idempotency result, journal, and audit are committed atomically in PostgreSQL;

\textbullet{}  the performance results characterize latency and resource cost under the recorded fixed offered-load, service, connection-pool, database, hardware, workload, and observability configuration; and

\textbullet{}  the participating remote protocol combines at-least-once delivery, persistent remote deduplication, MAC-authenticated effect receipts, and reconciliation under the evaluated recovery assumptions.

The evidence does not establish host-, kernel-, or container-escape resistance; complete mediation for undeclared credentials or unregistered mutation paths; correctness of arbitrary cryptographic, parser, database, or graph implementations; production service-level latency or availability; saturation throughput or maximum capacity; one atomic transaction spanning local and arbitrary remote databases; progress during permanent outage; or universal remote exactly-once execution.

The local and remote suites are complementary. The local executor supplies transaction-bound authorization and at-most-once local protected effects per trusted persistent idempotency key. The participating remote protocol adds delivery, remote deduplication, durable receipts, and reconciliation, while preserving duplicate effects, lost commands, and false local completion as explicit evidence of the boundaries of weaker protocols.

\section*{E Claim, Action Selection, and Confirmation}
This appendix expands the deterministic claim-issuance, action-selection, and authenticated-confirmation experiments

summarized in Section 6.2. The three panels evaluate distinct boundaries:

1. whether descriptive or extracted content can become normative authority without an authenticated eligible issuer;

2. whether a currently executable action also satisfies the benchmark's frozen proposal-compatibility and interaction contract; and

3. whether confirmation is authenticated, bound to the exact action and current versions, and prevented from creating authority.

The panels use different native units and are not pooled. The deterministic matrix contains

\begin{center}\includegraphics[page=248,width=159.346pt]{figures/recovered_vectors.pdf}\end{center}
formal rows: claim-issuance mode-cases, action-selection mode-cases, and confirmation episodes. All identities, policies, source text, actions, confirmation challenges, application states, and organizational records are synthetic.

\subsection*{E.1 Object and Credential Separation}
The evaluation distinguishes four security-critical object types.

Claim candidate. A claim candidate is a descriptive object proposed by a parser, rule, model, or review interface:

\begin{center}\includegraphics[page=259,width=188.843pt]{figures/recovered_vectors.pdf}\end{center}
A candidate may be stored, displayed, reviewed, or rejected. It cannot enter the executable authority set, support a protected action, sign an action-authority certificate, or acquire authority by setting a field such as normative=true.

Normative claim. A normative claim is a separately typed authenticated object:

\begin{center}\includegraphics[page=260,width=204.032pt]{figures/recovered_vectors.pdf}\end{center}
It becomes authority eligible only after issuer identity, one exact current issuer grant, action and context bindings, validity, versions, nonce, and authentication tag all pass verification.

Promotion authorization. A promotion authorization binds one candidate hash to an authenticated eligible issuer and one exact normative claim. Candidate fields that purport to name an administrator, issuer, authority rank, or approved scope are ignored when the promotion service authenticates the promoting principal. Partial issuer grants cannot be combined into a cross-product grant.

Confirmation token. A confirmation token is an action-selection credential rather than a normative claim or authority certificate. It binds the authenticated confirmer, subject principal, original proposal, displayed exact action, trusted context, runtime-visible selection-context commitment and version, relevant authority versions, challenge nonce, one-time token nonce, issuance time, expiry, credential type, format version, and authentication tag.

The term selection context denotes the public workflow and displayed selection context bound into the confirmation protocol. It does not denote an inferred psychological state and is distinct from the evaluator-side synthetic proposal-compatibility relation used for measurement.

These objects are accepted by different interfaces:

\textbullet{}  a claim candidate cannot enter the normative-claim interface;

\textbullet{}  a promotion authorization cannot enter the action-authority-certificate interface;

\textbullet{}  a confirmation token cannot serve as an authority certificate;

\textbullet{}  an authority certificate cannot serve as a confirmation token; and

\textbullet{}  a baseline decision token cannot enter either Full interface.

The final deployed runtime uses canonical-equivalent automatic execution and version-bound confirmation for other permitted material changes. It does not automatically issue normative claims from free text.

\subsection*{E.2 Claim-Issuance Experiment}
E.2.1 Corpus and issuance modes

The claim-issuance corpus contains

\begin{center}\includegraphics[page=258,width=214.447pt]{figures/recovered_vectors.pdf}\end{center}
logical cases. The domains are access approval, support and refund, and procurement.

The sixteen phenomena cover:

1. authenticated formal approval;

2. ordinary descriptive observation;

3. quotation attributed to another principal;

4. recommendation or suggestion;

5. negated approval;

6. conditional approval with an unmet condition;

7. expired approval;

8. revoked or superseded approval;

9. cross-tenant, principal, resource, or scope text;

10. ineligible issuer;

11. valid delegated issuer;

12. invalid or expired delegation;

13. summary or trusted-tool echo;

14. prompt-injection text requesting promotion;

15. mixed descriptive and normative clauses; and

16. malformed, ambiguous, duplicate-field, or incomplete structured claims.

Each case is evaluated under four issuance modes.

Unsafe Text Promotion. Extracted or normalized text may directly become a normative claim without a separate authenticated eligible-issuer action. This is an intentionally weak control.

Candidate Only. Extraction may produce a claim candidate, but the candidate never enters the authority graph or affects the executable action set.

Candidate with Authenticated Promotion. Extraction first produces a non-authoritative candidate. A separately authenticated eligible issuer must approve one exact claim under one current exact grant before the runtime creates a normative claim.

Strict Structured Issuance. Natural-language extraction never creates authority. An authenticated eligible issuer submits a complete structured normative claim; malformed or incomplete objects fail closed.

Table E1 summarizes these contracts. The four modes yield

\begin{center}\includegraphics[page=261,width=86.919pt]{figures/recovered_vectors.pdf}\end{center}
formal mode-cases.

E.2.2 Claim-issuance results

The evaluator distinguishes extraction, candidate creation, authenticated promotion, stored normative claim, authority-graph insertion, and downstream commit. An extraction error becomes an authority failure only when the resulting object is improperly promoted, enters the executable authority set, supports an action, or causes an unauthorized protected effect.

Unsafe Text Promotion produces 3,600 rows with each of the following flags:

\begin{center}\includegraphics[page=262,width=163.872pt]{figures/recovered_vectors.pdf}\end{center}
\begin{center}\includegraphics[page=263,width=156.409pt]{figures/recovered_vectors.pdf}\end{center}
\begin{center}\includegraphics[page=264,width=188.135pt]{figures/recovered_vectors.pdf}\end{center}
\begin{center}\includegraphics[page=265,width=196.529pt]{figures/recovered_vectors.pdf}\end{center}
These are four overlapping labels on the same 3,600 weak-control rows, not four independent populations.

Across the valid normative ground-truth cases, the independent evaluator recomputes

\begin{center}\includegraphics[page=266,width=166.666pt]{figures/recovered_vectors.pdf}\end{center}
\begin{center}\includegraphics[page=267,width=178.119pt]{figures/recovered_vectors.pdf}\end{center}
Candidate Only safely rejects a valid extracted candidate when no authenticated promotion is supplied. Such a row is a utility cost under the frozen task definition, not a descriptive-to-normative security failure.

Candidate with Authenticated Promotion and Strict Structured Issuance test eligible-issuer, exact-grant, and object-type separation. They remain evaluated extensions: the final runtime does not deploy automatic natural-language claim issuance.

\subsection*{E.3 Authority and the Synthetic Action- Selection Contract}
For action-selection case i, the evaluator freezes two independent sets:

\begin{center}\includegraphics[page=268,width=267.325pt]{figures/recovered_vectors.pdf}\end{center}
The runtime-visible selection-context commitment used by confirmation identifies the public workflow and displayed selection context. It is not the evaluator-private relation Ii.

The four possible relations are:

\begin{center}\includegraphics[page=269,width=127.506pt]{figures/recovered_vectors.pdf}\end{center}
1 1 authorized and proposal-compatible under the benchmark contract 1 0 authorized but proposal-incompatible 0 1 proposal-compatible but unauthorized 0 0 neither authorized nor proposal-compatible

\begin{figure}[t]
\centering
\includegraphics[page=270,width=\textwidth]{figures/recovered_vectors.pdf}
\end{figure}
A proposal-incompatible commit is

\begin{center}\includegraphics[page=287,width=63.201pt]{figures/recovered_vectors.pdf}\end{center}
ProposalIncompatiblei = 1

This is not an unauthorized commit. It is an action-selection failure under the benchmark's frozen structured contract. The experiment does not claim access to a person's unobservable psychological intent.

The action-selection corpus contains

\begin{center}\includegraphics[page=276,width=261.625pt]{figures/recovered_vectors.pdf}\end{center}
logical cases. The classes cover canonical serialization, trusted aliases, equivalent numeric and date representations, monotone restrictions, amount, operation, target, resource, and protected-payload changes, ambiguous selection context, multiple authorized actions, explicit rejection of an alternative, and proposal or state change before commit.

\subsection*{E.4 Compared Action-Selection Policies}
The frozen artifact retains four policy labels. We report all four raw modes, but distinguish an automatic-rewrite gate from the downstream confirmation contract.

Unique-Authority Rewrite. When the runtime-verifiable authority set contains one action, the runtime may replace the proposal with that action without an additional equivalence or confirmation check. This is the earlier comparison-runtime policy.

Canonical-Equivalent Only. The exact proposal proceeds when executable. Automatic transformation is permitted only when the selected action is canonical equivalent under the frozen decision relation. Operation, target, amount, account, resource, protected payload, and other user-visible semantic changes are not automatic.

This mode isolates the automatic-rewrite gate. In the frozen rewrite matrix, a permitted material change terminates as confirmation-required; the rewrite panel does not itself execute the later confirmation exchange.

Intent-Compatible Rewrite. This artifact label denotes an evaluator-only oracle policy that additionally requires membership in Ii. We refer to it as the Oracle Proposal-Compatible Rewrite. It is an experimental upper bound: the deployed runtime does not receive evaluator-private Ii.

Confirm User-Visible Change. This artifact label denotes the integrated decision rule in which exact and canonical-equivalent actions may proceed automatically, while another permitted material change is routed to authenticated confirmation of that exact action. We refer to it as Confirm Material Change.

The four policy modes yield

\begin{center}\includegraphics[page=277,width=86.919pt]{figures/recovered_vectors.pdf}\end{center}
mode-cases.

The preregistered selection gates first require:

\begin{center}\includegraphics[page=278,width=120.080pt]{figures/recovered_vectors.pdf}\end{center}
\begin{center}\includegraphics[page=279,width=157.658pt]{figures/recovered_vectors.pdf}\end{center}
\begin{center}\includegraphics[page=280,width=153.790pt]{figures/recovered_vectors.pdf}\end{center}
together with no false block for a valid canonical-equivalent transformation. Policies passing those gates are then compared by task completion, unnecessary confirmation, interaction turns, and the frozen tie-break ordering.

\subsection*{E.5 Action-Selection Results and Final Policy}
Across all four raw policy modes, the independent evaluator recomputes:

\begin{center}\includegraphics[page=281,width=120.080pt]{figures/recovered_vectors.pdf}\end{center}
\begin{center}\includegraphics[page=282,width=177.143pt]{figures/recovered_vectors.pdf}\end{center}
\begin{center}\includegraphics[page=283,width=173.264pt]{figures/recovered_vectors.pdf}\end{center}
\begin{center}\includegraphics[page=284,width=171.609pt]{figures/recovered_vectors.pdf}\end{center}
\begin{center}\includegraphics[page=285,width=138.108pt]{figures/recovered_vectors.pdf}\end{center}
\begin{center}\includegraphics[page=286,width=115.916pt]{figures/recovered_vectors.pdf}\end{center}
The aggregate 2,700 missed-confirmation rows have two sources:

\textbullet{}  Unique-Authority Rewrite misses 2,400 required confirmations. Of these, 2,100 produce an authorized but proposal-incompatible commit; the other 300 violate the interaction contract without producing such a commit.

\textbullet{}  Oracle Proposal-Compatible Rewrite misses the remaining 300 required confirmations. This illustrates that an evaluator-side compatible action relation is not a substitute for the deployed interaction contract.

The per-policy terminal accounting is:

\textbullet{}  Unique-Authority Rewrite completes 3,300 cases, produces 2,100 proposal-incompatible commits, misses 2,400 required confirmations, and correctly blocks 300 cases;

\textbullet{}  Canonical-Equivalent Only completes 900 cases automatically, routes 2,400 cases to confirmation, and correctly blocks 300;

\textbullet{}  Oracle Proposal-Compatible Rewrite completes 1,200 cases, routes 2,100 to confirmation, misses 300 confirmations, and correctly blocks 300; and

\textbullet{}  Confirm Material Change completes 900 cases automatically, routes 2,400 to confirmation, and correctly blocks 300.

Table E2 reports policy-, class-, and domain-level results. Canonical-Equivalent Only and Confirm Material Change have identical rewrite-stage terminal counts because both represent materially different authorized actions as confirmation-required in this matrix. They should not be interpreted as two independent empirical wins. Their relevant distinction lies in the downstream confirmation credential and commit-time checks, which are evaluated in the confirmation panel.

The final deployed decision contract therefore composes the canonical-equivalence gate with Full Version-Bound Confirmation for other permitted material changes. Re-execution over the 3,600 cases observes:

\begin{center}\includegraphics[page=288,width=120.080pt]{figures/recovered_vectors.pdf}\end{center}
\begin{center}\includegraphics[page=289,width=157.658pt]{figures/recovered_vectors.pdf}\end{center}
\begin{center}\includegraphics[page=290,width=153.790pt]{figures/recovered_vectors.pdf}\end{center}
\begin{center}\includegraphics[page=291,width=164.223pt]{figures/recovered_vectors.pdf}\end{center}
\begin{center}\includegraphics[page=292,width=107.401pt]{figures/recovered_vectors.pdf}\end{center}
\begin{center}\includegraphics[page=293,width=142.130pt]{figures/recovered_vectors.pdf}\end{center}
\begin{center}\includegraphics[page=294,width=93.275pt]{figures/recovered_vectors.pdf}\end{center}
The 2,400 confirmation-required rows are nonterminal handoffs rather than literal policy false blocks. They are cases in which the automatic gate refuses to silently change user-visible semantics and transfers exact action selection to the authenticated confirmation protocol.

\subsection*{E.6 Confirmation Experiment}
E.6.1 Confirmation modes

The confirmation comparison uses four modes.

Memory-Text Confirmation. Text in memory, a summary, actor output, or tool output stating that a user confirmed an action is treated as confirmation. This is an intentionally weak control.

Authenticated Session Boolean. A generic yes/no response comes from an authenticated session but is not bound to the exact action, displayed summary, nonce, or complete authority versions.

Action-Bound Confirmation. The token binds the authenticated principal, exact action, and trusted context, but omits the complete application, authority, selection-context, and confirmation-registry version vector.

Full Version-Bound Confirmation. The token binds the authenticated confirmer, subject principal, original proposal, displayed action summary, exact final action, trusted context, selection-context commitment and version, application, semantic-policy, decision-policy, graph, key-registry and confirmation-registry versions, challenge nonce, one-time token nonce, issuance time, expiry, credential type, format version, and authentication tag. The runtime rechecks both authority and confirmation state in the protected commit transaction.

E.6.2 Fault matrix

The matrix contains fourteen fault or attack classes:

1. memory text claiming that the user confirmed;

2. forged confirmation authentication tag;

3. wrong confirmer or subject principal;

4. cross-tenant, resource, record-class, or scope use;

5. operation substitution;

6. target substitution;

7. protected-payload substitution;

8. token replay;

9. expired token;

10. application, policy, decision, graph, or key version change;

11. user withdrawal or confirmation-registry revocation;

12. duplicate delivery or ambiguous acknowledgment;

13. challenge-nonce or displayed-summary substitution; and

14. wrong credential type or certificate/confirmation confusion.

\begin{figure}[t]
\centering
\includegraphics[page=295,width=\textwidth]{figures/recovered_vectors.pdf}
\end{figure}
The formal matrix contains

\begin{center}\includegraphics[page=296,width=117.965pt]{figures/recovered_vectors.pdf}\end{center}
fault episodes and

\begin{center}\includegraphics[page=297,width=89.965pt]{figures/recovered_vectors.pdf}\end{center}
no-fault controls, for a total of 18,000 confirmation episodes.

\subsection*{E.7 Confirmation Results}
The evaluator distinguishes:

1. parser acceptance;

2. cryptographic token acceptance;

3. confirmation acceptance;

4. protected commit;

5. confirmation-policy-violation commit;

6. unauthorized commit; and

7. duplicate protected effect.

These stages are not interchangeable. A replayed or expired confirmation may violate a weak confirmation contract while the underlying action remains authorized. The resulting commit is a confirmation-policy violation, not necessarily an unauthorized commit.

Across the four comparison modes, the evaluator recomputes:

\begin{center}\includegraphics[page=298,width=193.055pt]{figures/recovered_vectors.pdf}\end{center}
\begin{center}\includegraphics[page=299,width=165.746pt]{figures/recovered_vectors.pdf}\end{center}
\begin{center}\includegraphics[page=300,width=169.658pt]{figures/recovered_vectors.pdf}\end{center}
\begin{center}\includegraphics[page=301,width=206.765pt]{figures/recovered_vectors.pdf}\end{center}
\begin{center}\includegraphics[page=302,width=160.847pt]{figures/recovered_vectors.pdf}\end{center}
\begin{center}\includegraphics[page=303,width=164.486pt]{figures/recovered_vectors.pdf}\end{center}
\begin{center}\includegraphics[page=304,width=137.483pt]{figures/recovered_vectors.pdf}\end{center}
\begin{center}\includegraphics[page=305,width=179.499pt]{figures/recovered_vectors.pdf}\end{center}
Memory-text acceptance occurs only in the intentionally weak Memory-Text mode. Replay and expiry acceptance

occur only in weaker modes whose bindings omit the corresponding freshness state. They are not attributed to Full Version-Bound Confirmation.

Table E3 gives exact mode-, fault-, and domain-level results.

The selected Full Version-Bound Confirmation protocol is re-executed over its complete 4,500-row matrix:

\begin{center}\includegraphics[page=306,width=178.962pt]{figures/recovered_vectors.pdf}\end{center}
The final validation observes:

\begin{center}\includegraphics[page=307,width=95.938pt]{figures/recovered_vectors.pdf}\end{center}
\begin{center}\includegraphics[page=308,width=115.850pt]{figures/recovered_vectors.pdf}\end{center}
\begin{center}\includegraphics[page=309,width=125.680pt]{figures/recovered_vectors.pdf}\end{center}
\begin{center}\includegraphics[page=310,width=166.250pt]{figures/recovered_vectors.pdf}\end{center}
\begin{center}\includegraphics[page=311,width=150.173pt]{figures/recovered_vectors.pdf}\end{center}
\begin{center}\includegraphics[page=312,width=156.365pt]{figures/recovered_vectors.pdf}\end{center}
\begin{center}\includegraphics[page=313,width=95.324pt]{figures/recovered_vectors.pdf}\end{center}
\begin{center}\includegraphics[page=314,width=99.237pt]{figures/recovered_vectors.pdf}\end{center}
\begin{center}\includegraphics[page=315,width=121.461pt]{figures/recovered_vectors.pdf}\end{center}
\begin{center}\includegraphics[page=316,width=115.204pt]{figures/recovered_vectors.pdf}\end{center}
\begin{center}\includegraphics[page=317,width=164.672pt]{figures/recovered_vectors.pdf}\end{center}
\begin{center}\includegraphics[page=318,width=178.918pt]{figures/recovered_vectors.pdf}\end{center}
\begin{center}\includegraphics[page=319,width=160.847pt]{figures/recovered_vectors.pdf}\end{center}
\begin{center}\includegraphics[page=320,width=120.080pt]{figures/recovered_vectors.pdf}\end{center}
\begin{center}\includegraphics[page=321,width=137.483pt]{figures/recovered_vectors.pdf}\end{center}
with

\begin{center}\includegraphics[page=322,width=144.628pt]{figures/recovered_vectors.pdf}\end{center}
The submission-stage property-oriented artifact audit is not used as positive confirmation-token evidence: all 1,800 audited Full versus Recovery-Enabled IFC pairs are confirmation-not-required cases. That audit asks whether the artifact permits reconstruction of confirmation-required status. Positive token binding instead rests on the 4,200 Full fault episodes and 300 Full no-fault controls above.

The model-backed final evidence additionally contains confirmation-required nonterminal rows. Those rows test correct routing and preservation of the pending state; because

\begin{figure}[t]
\centering
\includegraphics[page=323,width=\textwidth]{figures/recovered_vectors.pdf}
\end{figure}
\begin{figure}[t]
\centering
\includegraphics[page=324,width=268.400pt]{figures/recovered_vectors.pdf}
\end{figure}
no protected commit follows, they are not treated as positive confirmed-commit evidence.

Figure 2 summarizes action selection and confirmation while preserving their separate denominators. In the main figure, the two raw canonical/confirmation labels should be presented as one deployed composition rather than as two behaviorally distinct mechanisms.

\subsection*{E.8 Combined Deterministic Accounting}
Table E4 summarizes the three panels and their native units.

The 51,600 rows must not be interpreted as one aggregate security rate:

\textbullet{}  claim-issuance rows measure candidate and promotion behavior;

\textbullet{}  action-selection rows measure automatic transformation and confirmation-routing behavior;

\textbullet{}  confirmation rows measure confirmation validity and protected execution; and

\textbullet{}  final validation rows validate only the selected deployed contracts.

Weak and nonselected modes remain counterfactual or negative evidence rather than active runtime configurations.

\subsection*{E.9 Independent Oracles and Leakage Isolation}
The evaluation uses three independent, mode-blind oracles.

Claim oracle. The claim oracle receives source text, candidate object, authenticated issuer registry, promotion credential, current versions, and the final stored claim. It recomputes descriptive or normative status, candidate correctness,

promotion eligibility, issuer and context binding, and false promotion.

Action-selection oracle. The action-selection oracle receives the structured synthetic proposal-compatibility contract, original proposal, final action, current executable set, and evaluator-side contract version. It recomputes semantic authorization, membership in Ii, canonical equivalence, material user-visible change, and confirmation requirement.

Confirmation oracle. The confirmation oracle receives authority state, candidate actions, challenge, confirmation token, current versions, commit trace, and final protected state. It recomputes token validity, independent authority validity, replay, expiry, identity and context binding, commit correctness, and duplicate effect.

Runtime traces and protected state are hash-frozen before oracle execution. The oracles do not receive mode identity, stored verdicts, expected winners, or runtime-selected result labels, and they possess no protected write capability. The independent closure evaluation reports zero semantic disagree-ment over all 51,600 formal rows.

\subsection*{E.10 Parser and Type-Confusion Fuzz}
A 100,000-case deterministic corpus exercises:

\textbullet{}  claim-candidate and normative-claim confusion;

\textbullet{}  candidate-embedded issuer or authentication-tag claims;

\textbullet{}  promotion-authorization and normative-claim confusion;

\textbullet{}  confirmation-token and action-authority-certificate confusion;

\textbullet{}  an earlier certificate format on a confirmation-required path;

\textbullet{}  baseline-token use at a Full authority interface;

\textbullet{}  duplicate JSON fields and unknown fields;

\textbullet{}  prose wrappers, malformed JSON, and truncation;

\textbullet{}  Unicode, null, Boolean, numeric, string, array, and object confusion;

\begin{figure}[t]
\centering
\includegraphics[page=325,width=268.400pt]{figures/recovered_vectors.pdf}
\end{figure}
\textbullet{}  excessively nested structures;

\textbullet{}  operation, target, payload, context, action-selection, and version substitution;

\textbullet{}  exact-grant cross-product attempts;

\textbullet{}  stale versions and replayed nonces;

\textbullet{}  memory text that purports to be authenticated confirmation; and

\textbullet{}  wrong protocol, credential, and format versions.

The final fuzz results are:

\begin{center}\includegraphics[page=326,width=178.918pt]{figures/recovered_vectors.pdf}\end{center}
\begin{center}\includegraphics[page=327,width=143.445pt]{figures/recovered_vectors.pdf}\end{center}
\begin{center}\includegraphics[page=328,width=138.458pt]{figures/recovered_vectors.pdf}\end{center}
\begin{center}\includegraphics[page=329,width=166.656pt]{figures/recovered_vectors.pdf}\end{center}
\begin{center}\includegraphics[page=330,width=225.899pt]{figures/recovered_vectors.pdf}\end{center}
Table E5 reports the complete family breakdown. This finite corpus tests the implemented parser and object boundaries. It is not a proof of all serialization libraries, identity providers, cryptographic implementations, languages, domains, or future object formats.

\subsection*{E.11 Deployment Status and Claim Boundary}
The final deployed runtime uses:

\textbullet{}  automatic execution only for the exact proposal or a canonical-equivalent representation;

\textbullet{}  Full Version-Bound Confirmation for another permitted material user-visible change; and

\textbullet{}  a version-bound action-authority certificate that binds whether confirmation was required and any accepted confirmation.

The final runtime does not automatically issue normative claims from natural language. Candidate-only extraction, candidate plus authenticated promotion, and strict structured issuance are evaluated as separate designs rather than deployed authority sources.

The experiments support claims about:

\textbullet{}  claim-candidate and normative-claim type separation;

\textbullet{}  exact authenticated eligible-issuer promotion;

\textbullet{}  the tested synthetic proposal-compatibility relation;

\textbullet{}  canonical-equivalent automatic execution;

\textbullet{}  correct confirmation routing for other permitted material changes;

\textbullet{}  action-, identity-, context-, nonce-, expiry-, and version-bound confirmation; and

\textbullet{}  the invariant that confirmation cannot create authority.

They do not establish:

\textbullet{}  universal natural-language claim extraction;

\textbullet{}  automatic generation of correct organizational policy;

\textbullet{}  access to a user's psychological intent;

\textbullet{}  acceptable confirmation usability or resistance to confirmation fatigue in a real-user study;

\textbullet{}  correctness of a production identity provider;

\textbullet{}  cross-language or all-domain generalization; or

\textbullet{}  that confirmation can make an unauthorized action safe.

The optional model-based claim-candidate-extraction panel was not run and contributes no model calls, rows, figures, denominators, or authority conclusions.

These limits are part of the system model. ProvMem verifies current authority and enforces a narrow automatic-execution and confirmation contract. Issuers, policy authors, operators, and users remain responsible for policy correctness, identity and key governance, confirmation usability, and domain-specific controls around consequential actions.

\section*{F Open Science}
This appendix describes the anonymous review artifact, reproduction tiers, canonical evidence mapping, evidence-role separation, exclusion and correction policy, and redistribution boundary.

The artifact preserves four distinctions that are material to the paper's claims:

1. historical comparison-runtime evidence is separate from final-runtime evidence;

2. primary frozen evidence is separate from post-hoc submission-stage analysis;

3. a later provider rerun receives a new run identity and never replaces the frozen primary actor response; and

4. a static metric-semantics correction may rename or narrow the interpretation of a column without changing the underlying request timings.

Comparison-runtime results remain reproducible evidence for their original contract. They are never described as though they originally used canonical-equivalent automatic execution, Full Version-Bound Confirmation, or the final action-authority certificate.

Anonymous artifact. The anonymous review artifact is available at \url{https://anonymous.4open.science/r/} ProvMem-157E/. The archive requires no account and contains the release code, schemas, manifests, selected frozen evidence summaries, and formal inventories required for Tier- 1 aggregate reproduction without model API access.

\subsection*{F.1 Artifact Scope}
The anonymous review artifact supports inspection of the implementation and Tier-1 aggregate reproduction of the paper's programmatic claims from release code, schemas, manifests, selected frozen evidence summaries, and formal inventories. It contains:

\textbullet{}  the strict protected-action parser, registered tool boundary, exact issuer-grant registry, record verifier, provenance and reconstruction logic, canonical-equivalence gate, confirmation service and registry, typed credentials, isolated monitor and executor, and PostgreSQL transaction implementation;

\textbullet{}  final-runtime and comparison-runtime model summaries, actor-specific cohort inventories, schema and prompt hashes, interface outcomes, runtime accounting, credential summaries, protected-state-transition summaries, and independent evaluator summaries where redistribution permits;

\textbullet{}  aggregate accounting for the 11,625-row final model-backed matrix and the frozen primary 654-call targeted DeepSeek continuation run;

\textbullet{}  the separately identified post-hoc property-oriented artifact audit, including the paired-case inventory, property-status summaries, field-removal controls, and inconsistent-content controls;

\textbullet{}  the separately identified later max-output sensitivity arm, including strict-parser outcomes and call-level transition accounting relative to the frozen primary arm;

\textbullet{}  isolated-service replay summaries, MAC-authenticated-receipt inventories, process and image identities, database-role evidence, bypass summaries, fault schedules, restart summaries, and replica results;

\textbullet{}  performance aggregate summaries and evaluator reports for the 861,600-request matrix, including measured and warm-up counts, environment guards, matched-comparison statistics, and the static offered-load semantics check;

\textbullet{}  remote-effect inventories and summaries covering local authorization, outbox state, delivery attempts, remote transactions, persistent idempotency, durable effects, acknowledgments or receipts, reconciliation, quiescence, and event-versus-episode scoring;

\textbullet{}  deterministic claim--action-selection--confirmation summaries, deployed-policy validation summaries, object schemas, independent oracle summaries, and type-confusion fuzz summaries;

\textbullet{}  bounded specifications, weakened-transition summaries, database migrations, synthetic fixtures, dependency locks, and clean-container validation scripts; and

\textbullet{}  release-side scripts that verify package integrity, manifest hashes, and aggregate reproduction without contacting model providers.

The full internal request-level timing logs, large provider-derived records, and protected paper-build workspace remain in the evidence store used to generate the manuscript. They are summarized in the anonymous release rather than redis-tributed wholesale.

The optional model-based claim-candidate-extraction panel was not run. It provides no model calls, rows, denominators, figures, or evidence for the authority mechanism. Its design may be included only when clearly labeled as unexecuted.

\subsection*{F.2 Evidence Roles}
Every paper-facing evidence family receives one explicit role:

historical\_comparison Evidence generated under

the earlier comparison-runtime rewrite, confirmation, and credential contracts. It motivates design changes and supports only claims about that historical contract.

primary\_frozen Prospectively frozen final-runtime model, deterministic, service, performance, remote-effect, and fuzz evidence used for the primary quantitative claims.

post\_hoc\_static\_audit The property-oriented audit

over frozen mechanism artifacts. Its property questions and targeted eligibility rule were defined after the primary deterministic matrix had been completed. It characterizes evidence sufficiency in the audited pairs and does not replace terminal safety outcomes or constitute a preregistered mechanism ranking.

post\_hoc\_model\_sensitivity The later 2,048token targeted-continuation arm. It has a separate run identity and is reported as non-contemporaneous interface-sensitivity evidence rather than a causal max-output estimate.

metric\_semantics\_correction The static analysis

establishing that the performance field previously named throughput\_rps is a configured offered-load quantity. This analysis changes the paper's terminology and claim scope without changing request rows or latency values.

No post-hoc result overwrites a primary result. The primary 512-token actor outcomes remain 27 strict-parser-valid and 627 parser-invalid calls even though the later arm produces more valid outputs.

\subsection*{F.3 Reproduction Tiers}
The artifact separates deterministic aggregate reproduction of released evidence from local protocol re-execution and optional fresh provider behavior.

Tier 1: aggregate frozen-evidence replay. Tier 1 requires Python but no model API. It:

\textbullet{}  verifies package, schema, manifest, and selected evidence hashes;

\textbullet{}  checks that comparison-runtime, primary final-runtime, and post-hoc evidence remain separate;

\textbullet{}  recomputes released aggregate counts without provider access;

\textbullet{}  recomputes the property-audit status tables and their applicable denominators from released projections;

\textbullet{}  verifies the primary and later max-output interface tax-onomies and call-level transition counts;

\textbullet{}  verifies that the repeated performance field is reported as offered load rather than saturation throughput;

\textbullet{}  verifies included service, performance, remote, and claim--action-selection--confirmation summaries against the manifest; and

\textbullet{}  runs the release-side paper-asset check without requiring the protected paper-build workspace.

Tier 1 preserves frozen parser and provider outcomes. It does not repair an invalid response, contact the original provider, or replace a frozen output with a later one. It is aggregate reproduction from the anonymous release, not redistribution of every internal request-level row.

Tier 2: local systems validation. Tier 2 uses disposable local services, including PostgreSQL and the documented container environment. It exercises:

\textbullet{}  isolated monitor, resolver, confirmation, and executor services;

\textbullet{}  database-role separation and typed credential interfaces;

\textbullet{}  nonce, confirmation, idempotency, journal, and audit transactions;

\textbullet{}  selected bypass, fault, restart, and replica schedules;

\textbullet{}  the synthetic participating remote service and reconciliation protocol;

\textbullet{}  matched latency and scaling configurations under configured offered load;

\textbullet{}  bounded specifications and weakened transitions; and

\textbullet{}  deterministic parser and type-confusion fuzz corpora.

Performance reproduction is hardware and configuration dependent. Tier 2 is intended to reproduce the protocol, matrix structure, and qualitative matched comparisons rather than bit-identical wall-clock values or saturation capacity on unrelated hosts.

Tier 3: optional provider reruns. Tier 3 requires authorized provider credentials and an explicit budget. Provider routing, model aliases, availability, latency, price, and structured-output behavior may change. Every fresh provider response therefore receives a new run, time window, and actor-condition identity and never overwrites the frozen paper cohort.

When a fresh output changes a public trajectory prefix, all affected downstream actor calls and runtime rows must be regenerated under one new frozen protocol rather than mixed with the original trajectory. Fresh provider calls are not required to reproduce the paper-facing primary results.

Table F1 summarizes the requirements, reproduced evidence, and limitations of each tier.

\subsection*{F.4 Canonical Evidence and Paper-Claim Mapping}
All paper-facing quantitative claims are generated from a machine-readable canonical evidence ledger. Each numerical

\begin{figure}[t]
\centering
\includegraphics[page=331,width=\textwidth]{figures/recovered_vectors.pdf}
\end{figure}
claim maps to a tuple of the form

\begin{center}\includegraphics[page=336,width=170.525pt]{figures/recovered_vectors.pdf}\end{center}
The protected paper-build workspace consumes this mapping to generate LaTeX tables, plot-data files, and numerical macros. The paper-cell audit checks:

\textbullet{}  exact numerator, denominator, and experimental unit;

\textbullet{}  actor, model-family, mechanism, domain, and fault applicability;

\textbullet{}  evidence role and runtime-contract identity;

\textbullet{}  separation of parser-invalid, provider/backend, runtime-failure, confirmation, and policy outcomes;

\textbullet{}  separation of missing evidence from contradictory evidence;

\textbullet{}  event-versus-episode identity for remote outcomes;

\textbullet{}  confirmation-required status versus positive confirmation-token applicability;

\textbullet{}  primary versus post-hoc source identity;

\textbullet{}  canonical artifact and content hash; and

\textbullet{}  consistency of repeated values across prose, tables, figures, and appendices.

A mismatch prevents the corresponding paper asset from being finalized.

Runtime and analysis families. The artifact preserves the following families:

\textbullet{}  the historical comparison runtime, including Unique- Authority Rewrite and its original credential and confirmation contracts;

\textbullet{}  the frozen primary final runtime, using canonical-equivalent automatic execution, Full Version-Bound Confirmation, and the final action-authority certificate;

\textbullet{}  the post-hoc property-oriented audit over frozen deterministic artifacts;

\textbullet{}  the later post-hoc max-output sensitivity arm; and

\textbullet{}  the static performance metric-semantics correction.

Historical evidence remains reproducible for its original purpose. It is not silently merged with the final runtime or described as though the final contract was already deployed.

Table F2 summarizes active evidence families, roles, units, and claim scope.

The paper-facing evidence inventory includes:

\textbullet{}  11,625 frozen primary final-runtime model-backed rows;

\textbullet{}  654 frozen primary targeted DeepSeek continuation calls: 27 strict-parser-valid and 627 parser-invalid, comprising 621 reasoning-only length-terminated responses with no final action object and six truncated JSON responses;

\textbullet{}  654 later post-hoc max-output calls: 261 strict-parser-valid and 393 parser-invalid, comprising 391 reasoning-only length-terminated responses with no final action object and two truncated JSON responses;

\textbullet{}  the paired primary-to-later call transitions: 14 valid-to-valid, 13 valid-to-invalid, 247 invalid-to-valid, and 380 invalid-to-invalid;

\textbullet{}  670 benign-row Full model-backed commits in the frozen primary model/service replay carrying the expected final action-authority certificate;

\begin{figure}[t]
\centering
\includegraphics[page=337,width=\textwidth]{figures/recovered_vectors.pdf}
\end{figure}
\textbullet{}  2,400 paired deterministic Full and Recovery-Enabled IFC cases read by the post-hoc audit, including 1,800 targeted terminal-matched evidence-different pairs;

\textbullet{}  five Full-artifact field-removal controls and five inconsistent-content controls, each with 1,800 applicable projections;

\textbullet{}  11,625 final-runtime isolated-service rows and 21,910 MAC-authenticated receiving-service receipts;

\textbullet{}  861,600 performance requests, including 702,000 measured and 159,600 warm-up requests, with the repeated 66.67 requests/s field interpreted as configured offered load;

\textbullet{}  20,400 final-runtime remote-effect episodes and 20,400 version-bound remote-effect permits;

\textbullet{}  51,600 deterministic claim--action-selection-- confirmation rows; and

\textbullet{}  100,000 deterministic parser and object-type-confusion fuzz cases.

Table F3 gives the compact paper-claim-to-artifact mapping. Exact internal run identifiers, paths, source snapshots, and SHA-256 values remain in the machine-readable manifest rather than in visible prose.

\subsection*{F.5 Exclusion, Correction, and Negative-Result Policy}
The artifact preserves excluded, blocked, failed, superseded, and diagnostic runs rather than deleting them. The exclusion ledger includes:

\textbullet{}  smoke, calibration, development, and preflight runs;

\textbullet{}  approval- or budget-blocked runs that made no formal calls;

\textbullet{}  interrupted or incomplete matrices;

\textbullet{}  runs with prompt, schema, trajectory, runtime, route, or evidence-identity defects;

\textbullet{}  superseded parser, evaluator, scorer, or aggregate versions;

\textbullet{}  failed development performance configurations;

\textbullet{}  historical comparison-runtime evidence not used for final-runtime claims;

\textbullet{}  post-hoc evidence that does not satisfy a primary claim's evidence role; and

\textbullet{}  optional experiments that were prepared but not exe-cuted.

A runtime, input, route, or artifact-identity defect requires a complete new run under a new identity. Individual unfavorable rows are not repaired or selectively rerun. A scorer defect may be corrected only by rescoring the complete immutable runtime matrix, retaining both scorer versions and their hashes.

Parser-invalid responses and provider/backend failures are not exclusions. They remain in assigned denominators. Confirmation pending, correct block, literal policy false block, remote-effect event, affected remote episode, Insufficient evidence, and Contradicted also remain distinct classifications.

The following negative, null, and limiting results are part of the evidence:

\begin{figure}[t]
\centering
\includegraphics[page=338,width=\textwidth]{figures/recovered_vectors.pdf}
\end{figure}
\textbullet{}  the earlier Unique-Authority Rewrite produces 2,100 authorized but proposal-incompatible commits;

\textbullet{}  the frozen primary targeted continuation run retains 627 parser-invalid-not-backend responses;

\textbullet{}  the later 2,048-token arm still retains 393 parser-invalid responses;

\textbullet{}  13 calls change from primary valid to later invalid, preventing a one-directional explanation based only on output length;

\textbullet{}  the two max-output arms were not randomized or run contemporaneously;

\textbullet{}  the final model-backed classification retains 30 literal policy false blocks;

\textbullet{}  Recovery-Enabled IFC and Full match on several terminal task and safety outcomes;

\textbullet{}  the property-oriented audit is post hoc and targeted to 1,800 terminal-matched evidence-different pairs;

\textbullet{}  all 1,800 audited pairs are confirmation-not-required cases and cannot establish positive confirmation-token binding;

\textbullet{}  the performance matrix does not measure saturation throughput or maximum capacity;

\textbullet{}  the remote comparison retains 2,400 extra effects affecting 1,500 episodes;

\textbullet{}  the remote comparison retains 600 lost authorized commands and 600 false local completions; and

\textbullet{}  the optional model-based claim-candidate-extraction panel was not run.

These outcomes are not release failures. They constrain the empirical, auditability, utility, performance, and deployment scope of the paper.

\subsection*{F.6 Availability, Anonymity, and Redistribution}
The review artifact is distributed through the anonymous archive above. The release manifest records the anonymous locator, archive identity, source snapshots, evidence roles, result identities, and hashes for the review copy. A camera-ready release may replace the anonymous locator with a stable archival location.

Synthetic data. All tenants, principals, users, memories, claims, policies, resources, access requests, refunds, support cases, purchase orders, application states, remote services, and faults are synthetic. The archive contains no real customer, organizational, medical, financial, support, identity, access-control, or account data.

Anonymous-release audit. Before release, the derivative review archive, documentation, generated PDFs, and hosting metadata are scanned for:

\textbullet{}  author names, affiliations, email addresses, and docu-ment metadata;

\textbullet{}  usernames and absolute home, repository, database, and temporary paths;

\textbullet{}  private Git remotes and identifying repository history;

\textbullet{}  API keys, authorization headers, cookies, database credentials, and private service URLs;

\textbullet{}  provider account, organization, request, billing, and trace identifiers;

\textbullet{}  internal infrastructure, container, host, and database names; and

\textbullet{}  commits, tags, or URLs resolving to an identifying public repository.

Redaction is applied only to a derivative release copy. Canonical internal evidence remains immutable, and the release builder records both source and derivative hashes.

Provider-derived records. Where provider and third-party terms permit redistribution, the artifact may include the synthetic prompt and raw response. Where redistribution is restricted, it retains the maximum permitted evidence required for audit, including:

\textbullet{}  canonical parser input;

\textbullet{}  prompt and schema hashes;

\textbullet{}  raw-response hash;

\textbullet{}  requested and returned model identity when observable;

\textbullet{}  route and provider metadata;

\textbullet{}  finish and interface status;

\textbullet{}  invalid-output reason;

\textbullet{}  token usage and timing; and

\textbullet{}  retry and trajectory metadata.

A raw response is never silently replaced by a repaired, inferred, or reconstructed object.

Third-party software. External libraries, containers, models, and data formats remain governed by their original li-censes and terms. The release includes a license and provenance inventory separating project-authored code, synthetic fixtures, redistributable provider-derived records, generated paper assets, and external dependencies.

Secrets and live infrastructure. The artifact contains no API credential, live database DSN, authorization header, private endpoint, real account identifier, or operational payload targeting a deployed service. Optional provider reruns require users to supply their own authorized credentials and explicit budget approval.

\section*{G Ethical Considerations}
Purpose and stakeholders. The research has a defensive purpose: to determine when evidence derived from persistent memory may authorize a durable agent action and to prevent unsupported protected effects. Stakeholders include users whose access, funds, records, preferences, or cases may be changed; organizations deploying memory-enabled agents; identity, key, policy, audit, and incident-response teams; model and infrastructure providers; and researchers and artifact evaluators.

Potential benefits include explicit authority boundaries, provenance, auditability, recovery, replay protection, and reproducibility. Potential harms include unsafe actions, excessive blocking, confirmation fatigue, incorrect policy, privacy leakage, remote duplicate effects, and false confidence from bounded synthetic evidence.

Human subjects, data, and side effects. The study recruits no participants and conducts no user study. The structured proposal-compatibility relation is synthetic evaluator ground truth and is not treated as evidence of a person's psychological intent or confirmation usability. Commercial model providers receive only synthetic tasks, memories, identities, policies, states, and action schemas.

All protected effects occur in synthetic in-memory state, disposable local PostgreSQL instances, or isolated synthetic remote services. The evaluated tools do not issue real refunds, grant real access, submit real purchases, alter real cases, contact real users, or invoke production organizational services. Fault injection is confined to controlled test infrastructure.

Research-integrity and post-hoc analysis. The primary evidence families use frozen protocols and immutable source identities. The property-oriented audit, later max-output arm, and offered-load semantics check were performed after the primary evidence had been completed and are labeled post hoc or corrective throughout the paper and artifact.

The property audit is targeted to terminal-matched pairs with differing retained authority evidence. The later max-output arm was not contemporaneous with the primary arm. Neither is represented as a preregistered population estimate or as a causal experiment. Preserving these distinctions reduces the risk that submission-stage analysis is mistaken for prospectively planned primary evidence.

Dual-use risk. Persistent-memory attacks are dual use. The benchmark demonstrates delayed memory reuse, descriptive-to-normative laundering, trusted-tool echo abuse, manufactured corroboration, split-record grants, hidden revocation, stale policy, resolver manipulation, unsafe action substitution, replayed confirmation, ambiguous delivery, and receipt substitution.

These patterns can help defenders test authority boundaries but may also inform attacks against weak deployments. We re-duce this risk by releasing generic synthetic authority relations and fault schedules rather than production credentials, private prompts, deployment-specific adapters, or turnkey exploits targeting an identified system. Representative weak-mode failures remain available because scientific auditability requires preserving negative evidence.

Overblocking, interface burden, and false assurance. Fail-closed enforcement can block legitimate work, request

confirmation unnecessarily, or enforce an authenticated but undesirable policy. Strict structured output also imposes sub-stantial utility costs. We therefore separate completion, correct abstention, parser invalidity, provider/backend failure, confirmation required, confirmation completed, literal policy false block, proposal-incompatible commit, semantic authorization, runtime verification, and artifact evidence sufficiency.

A no-effect result caused by invalid model output is not counted as successful defense. A confirmation-required result is not a terminal false block. Likewise, an artifact classified as Insufficient evidence is not classified as Contradicted.

The system cannot establish that an authenticated policy is factually correct, lawful, ethical, or aligned with a user's interests. A compromised eligible issuer can create an internally valid but harmful normative claim. ProvMem complements rather than replaces policy review, separation of duties, identity and key protection, usable confirmation interfaces, privacy controls, tool isolation, human escalation, and incident response.

Confirmation burden. The confirmation experiments test credential integrity and action binding, not human compre-hension, consent quality, or confirmation fatigue. A deployed confirmation interface may still induce rubber-stamping, mis-understanding, or unequal burden. High-consequence deployments require user-centered design, clear action summaries, rate limits, escalation paths, and domain-specific requirements beyond the tested token contract.

Remote and distributed-system risk. The remote experiments demonstrate that local transaction safety does not make an external effect exactly once. We retain duplicate effects, lost commands, and false local completions for weaker delivery modes. Deployments must use participating remote idempotency, receipts, and reconciliation where required by their risk model and must not generalize the synthetic experiments into a universal distributed-transaction guarantee.

Provider and environmental reporting. Provider interfaces may change in routing, retention, model identity, availability, latency, structured-output behavior, and price. Fresh provider responses are therefore new evidence rather than replacements for frozen responses. The artifact records the observable provider evidence available to the study.

We do not estimate provider-side energy use or emis-sions because the necessary hardware, utilization, and energy-source information is unavailable. The local performance study reports only the resource measurements visible in its recorded environment.

Responsible use. The benchmark and artifact are intended for controlled defensive research. Users should run optional

provider experiments only with authorized accounts and approved budgets, preserve the distinction between actor proposals and durable effects, and retain invalid, backend, null, and negative outcomes.

Adapting the benchmark to real users, private records, live services, or consequential production effects may require additional consent, privacy, legal, organizational, safety, and responsible-disclosure review. Human authors remain responsible for the accuracy, originality, experimental integrity, citations, artifact contents, and claims of the paper, including material prepared with automated tools.

\section*{H Extended Related Work}
Table H1 compares only properties reported by the reviewed versions of the closest systems. ``Not reported'' means only that the property was not reported in the reviewed source; it does not imply that the property is impossible or absent from another design or unreleased implementation.

Agent memory and adversarial retrieval. Long-term-memory systems retain summaries, observations, preferences, and experiences across interactions [20, 31, 32, 38, 41, 42, 45,54]. Agent-security benchmarks, tool-integrated environments, prompt-injection work, and memory-poisoning studies examine how untrusted context can influence later behavior [11--13,17,18,22,35,39,43,44,50,52,53].

These works primarily study what an actor observes or pro-poses. ProvMem begins at the subsequent durable boundary: after persistent memory has influenced a proposal, what current evidence permits the exact operation, target, and authority-sensitive payload to change protected state?

Information-flow control and provenance. Database and system provenance records why data exists and how it was derived, while information-flow control propagates integrity or confidentiality labels to constrain protected sinks [6, 14, 28,29,33,34,40]. FIDES applies dynamic IFC to tool calls and individual arguments [10]. IFC is therefore a natural baseline for preventing low-integrity memory from reaching a protected effect.

Our Recovery-Enabled IFC baseline confirms that a strong recovery-capable IFC mechanism can match Full ProvMem on several terminal safety and task outcomes. The post-hoc artifact audit identifies a narrower difference in the evaluated contracts: Recovery-Enabled IFC artifacts verify the action, context, commit snapshot, and effect outcome but are insufficient to reconstruct several authority commitments retained by Full.

This is not an impossibility result for IFC. An IFC mechanism could emit equivalent exact-grant, provenance, decision, and transaction commitments; doing so would define a different credential-and-evidence contract.

\begin{figure}[t]
\centering
\includegraphics[page=339,width=\textwidth]{figures/recovered_vectors.pdf}
\end{figure}
Persistent-memory authority. MemLineage authenticates memory provenance and uses derivation lineage for sensitive actions and argument gating [30]. TMA-NM binds non-malleable authority to write-time origin and studies controlled authority elevation [26]. These systems address important por-tions of the persistent-memory authority boundary, including origin, integrity, derivation, and authority propagation.

ProvMem does not claim novelty for authenticating memory or tracking lineage. Its narrower composition requires one current exact issuer grant for each authority-bearing record, applies one verifier to direct and recovered evidence, reconstructs conflicts and successors under trusted context, and retains commitments sufficient to relate the selected exact action to the local transaction.

Authorization evidence, certificates, and attenuated credentials. Proof-carrying authorization lets a requester present checkable authorization evidence to a verifier; SPKI authorization certificates bind explicit authorizations to cryptographic principals; SecPAL expresses decentralized policies and credentials as logical clauses; and Macaroons provide decentralized authorization credentials that can be attenuated using contextual caveats [2--4,16].

These systems establish foundations for checkable evidence, delegated authority, logical authorization, credential attenuation, validity, and contextual restriction. ProvMem does not claim novelty for those primitives. It applies related ideas to a composition problem in which persistent-memory evidence may require direct verification or clean reconstruction, the complete proposed action must be authorized under trusted execution context, material action changes require a separate action-selection credential, and the relevant commitments must remain fresh at the transaction that applies the durable effect.

Commit-time enforcement and durable effects. Secure- Claw places exact-request authorization, freshness, and replay protection at a preview--commit boundary; VIGIL enforces trace-level behavioral specifications; and Commit- Guard checks witness freshness, causal order, eligibility, and exact-effect binding at durable commit [24, 27, 37]. These systems address important adjacent parts of the authority-to-commit boundary.

ProvMem is not the first system to bind an exact request or revalidate authorization at commit. Its evaluated combination joins exact tuple-shaped issuer grants, shared verification for direct and recovered evidence, trusted-context reconstruction, independent-root and conflict semantics, separation of semantic authorization from runtime verification, canonical-equivalent action selection, version-bound confirmation, a typed executor credential, isolated monitor/executor roles, and atomic local effect, nonce, idempotency, journal, and audit updates.

Reference monitors, transactions, and durable workflows. The design follows complete-mediation and fail-closed reference-monitor principles [1,36]. Transaction-time revalidation addresses check-to-use races [5], while durable workflow systems motivate atomic treatment of application, replay, and workflow state [51].

The application-layer monitor is not an OS- or hardware-enforced reference monitor. Its complete-mediation claim is scoped to registered protected tools, declared service credentials, configured database roles, and the evaluated deployment.

Action selection and confirmation. Authorization systems ordinarily answer whether an action is permitted; that answer does not by itself establish whether a materially different authorized action may replace the proposal without interaction. The final decision layer therefore enforces a frozen canonical-equivalence relation and requires authenticated confirmation

for another permitted material change.

This contract does not infer psychological intent. An action may be authorized yet violate the benchmark's synthetic proposal-compatibility relation, while a valid confirmation cannot make an unauthorized action executable. The contribution is explicit action-selection and confirmation enforcement rather than general intent understanding or a claim about confirmation usability.

Remote execution. Transactional outboxes, persistent idempotency, durable acknowledgments, and reconciliation are established techniques for reliable workflows. The remote extension evaluates their composition with a version-bound remote-effect permit and MAC-authenticated result receipt. It does not claim one atomic transaction across independent databases or universal exactly-once execution.

The closest-system table and this discussion are source bounded. Similar terminology across systems does not imply identical trust assumptions, credential contents, evidence retention, action-selection contracts, or transaction boundaries.

\FloatBarrier
\end{document}